\RequirePackage{silence}
\documentclass[]{llncs}
\let\llncsvec\vec\expandafter\let\expandafter\llncsvecbody\csname vec \endcsname
\expandafter\let\csname vec \endcsname\relax\def\vec{\mathaccent"017E }
\usepackage[utf8]{inputenc}
\usepackage[T1]{fontenc}
\usepackage{amsmath,amssymb,mathtools,bbm} 
\let\vec\llncsvec\expandafter\let\csname vec \endcsname\llncsvecbody
\usepackage[inline,shortlabels]{enumitem}
\usepackage[detect-weight=true]{siunitx}
\PassOptionsToPackage{hyphens}{url}\usepackage{hyperref}
\usepackage{cleveref}
\usepackage{algorithm}
\usepackage[noend]{algpseudocode}
\crefname{algocf}{alg.}{algs.}
\Crefname{algocf}{Algorithm}{Algorithms}
\usepackage{color,colortbl,etoolbox}
\robustify\bfseries
\usepackage{multirow}
\usepackage{subcaption}
\usepackage{csquotes} 
\usepackage[normalem]{ulem}
\usepackage{afterpage}
\usepackage{booktabs}

\usepackage{stackengine}

\usepackage{glossaries}
\usepackage{adjustbox}
\usepackage{wrapfig}

\usepackage[lwidth=0.25mm,ticklabelscale=0.75,labelscale=0.75,titlescale=1,legendscale=0.75,titleyshift=-1mm,opacity=0.25,mtype=*,msize=1.25pt]{plotmacros-v2}
\usetikzlibrary{external}

\usepackage[numbers,sort&compress]{natbib}

\usepackage{stmaryrd}
\SetSymbolFont{stmry}{bold}{U}{stmry}{m}{n} 
\usepackage{todonotes}
\usetikzlibrary{positioning}
\setlist[itemize,enumerate]{nosep}

\newcommand{\timestamp}{\ensuremath{\tau}}

\algrenewcommand\algorithmicindent{0.6em}
\algrenewcommand\alglinenumber[1]{{\color{gray} #1:}}
\algrenewcommand\textproc{\textnormal}
\newenvironment{stlalgorithm}
    {\begin{center}\begin{minipage}{\columnwidth}\small\begin{algorithmic}[1]}
    {\end{algorithmic}\end{minipage}\end{center}}
    
\newcommand{\runningexamplebox}[2]{%
  \begingroup
  \setlength{\fboxrule}{0.8pt}%
  \setlength{\fboxsep}{3pt}%
  \fcolorbox{yellow!65!orange}{yellow!7}{%
    \begin{minipage}[t]{\dimexpr\linewidth-2\fboxsep-2\fboxrule\relax}
      \footnotesize
      \colorbox{yellow!65!orange}{%
        \parbox{\dimexpr\linewidth-2\fboxsep\relax}{%
          \textcolor{white}{\bfseries Running Example -- #1}}}%
      \par\smallskip
      #2
    \end{minipage}}%
  \endgroup
}
\newcommand{\runningexample}[2]{%
  \par\medskip
  \noindent
  \runningexamplebox{#1}{#2}%
  \par\medskip
}
\newcommand{\runningexamplefloat}[4][tbp]{%
  \begin{figure}[#1]
    \phantomsection\label{#3}%
    \noindent
    \runningexamplebox{#2}{#4}%
  \end{figure}
}

\newcommand{\den}[1]{\llbracket #1\rrbracket}
\newcommand{\Rext}{\overline{\mathbb{R}}}
\newcommand{\restr}{\sqsubseteq}
\newcommand{\dom}{\operatorname{dom}}
\newcommand{\Dom}{\mathbb{D}}
\newcommand{\horizon}[1]{H(#1)}
\newcommand{\val}{\mathrm{val}}
\newcommand{\covers}{\mathrm{covers}}
\newcommand{\tsf}{\mathrm{ts}}
\newcommand{\ctxfn}{\mathrm{eval}}
\newcommand{\lo}{\mathrm{lo}}
\newcommand{\hi}{\mathrm{hi}}

\usepackage{xspace}
\def\ie{\emph{i.e.}\xspace}

\def\eg{e.g.\xspace}

\def\vs{vs.\xspace}

\glsdisablehyper

\usepackage{glossaries}
\newacronym{spe}{SPE}{stream processing engine}
\newacronym{stl}{STL}{signal temporal logic}
\newacronym{strel}{STREL}{spatio-temporal reach and escape logic}
\newacronym{mitl}{MITL}{metric interval temporal logic}
\newacronym{mtl}{MTL}{metric temporal logic}
\newacronym{mfotl}{MFOTL}{metric first-order temporal logic}
\newacronym{mcu}{MCU}{meter concentrator unit}

\def\rtamt{RTAMT\xspace}
\def\tessla{TeSSLa\xspace}
\def\tempo{TEMPO\xspace}
\def\tesslaP{TL-P\xspace}
\def\tesslaM{TL-M\xspace}
\def\tesslaT{TL-T\xspace}

\DeclareSIUnit\tuple{t}

\newcommand{\remove}[1]{}

\title{\tempo: Bridging Signal Temporal Logic and Stream Processing for Scalable Monitoring}
\author{Vincenzo Gulisano\inst{1} \and Laura Nenzi\inst{2} \and Simone Silvetti\inst{2} \and Nir Piterman\inst{3} \and Eric Medvet\inst{2}}
\authorrunning{V. Gulisano et al.}
\institute{Chalmers University of Technology and University of Gothenburg, Sweden\\ \email{vincenzo.gulisano@chalmers.se}
\and University of Trieste, Italy\\ \email{lnenzi@units.it}, \email{simone.silvetti@dia.units.it}, \email{emedvet@units.it}
\and University of Gothenburg and Chalmers University of Technology, Sweden\\ \email{piterman@chalmers.se}}

\begin{document}

\maketitle

\begin{abstract}
    \Gls{stl} provides formal specifications for monitoring simulations and real-time systems.
    Applying many specifications to thousands of distributed sources, however, requires external orchestration and exposes parallelism only at whole-monitor granularity. \Glspl{spe}, distributed systems for continuous data analysis, provide parallel execution, event-time and out-of-order processing, but lack equally rich temporal interfaces.
    
    We introduce \tempo, a framework that bridges this gap by separating temporal semantics from stream execution.
    At its core, we define an intermediate operator that manages temporal context independently of individual \gls{stl} operators, enabling their compilation into queries composed of basic \gls{spe} operators.
    We instantiate the framework for bounded future-time \gls{stl} over piecewise-constant signals and prove the correctness of the compilation, including preservation of \gls{stl} semantics, output coverage, and composability.
    
    We implement \tempo on Apache Flink, and evaluate it on smart-meter workloads involving hundreds to thousands of signals, comparing it with \rtamt, an online \gls{stl} monitor, and \tessla, a stream runtime verification framework.
    \tempo achieves higher throughput than both baselines while supporting out-of-order inputs.
    As the number and complexity of formulae grow, it remains faster and more CPU-efficient than both.
\end{abstract}
\glsresetall
\section{Introduction}
\label{sec:introduction}
Modern cyber-physical systems, including smart grids and vehicular networks~\cite{bartocci2018survey}, integrate thousands of sensors producing continuous data streams.
Their data, critical to managing organizations, may be noisy, delayed, or out-of-order, and must be checked before use.
Two factors complicate this: in edge-to-cloud deployments, bandwidth and latency constraints limit centralization and require parallel analysis near the sources; and requirements come from heterogeneous domain teams with limited expertise in developing correct, scalable applications~\cite{bortolussi2019automatic}.

\runningexample{Part 1: Motivation}{
Consider a smart grid with thousands of smart meters that periodically report households' energy consumption.
Their readings support adaptive tariffs and must be checked against analyst-defined specifications at arrival rate.
Meters cannot host this analysis, while centralization may violate bandwidth or latency constraints.
Monitoring can instead run at \glspl{mcu}, edge servers processing hundreds or thousands of meters.
Each \gls{mcu} must apply many temporal specifications despite heterogeneous rates and out-of-order readings.
}

Different communities address complementary parts of this problem.
Runtime verification makes the intended analysis explicit through formal specifications.  
Among temporal logics, \gls{stl} \cite{maler2004monitoring,donze2013efficient} is a widely used formalism for specifying temporal properties of real-valued signals over dense time.
\Gls{stl} admits both Boolean and quantitative semantics, the latter providing a measure of robustness that quantifies the degree to which a signal satisfies or violates a specification.
Several tools, including Breach~\cite{donze2010breach}, S-TaLiRo~\cite{annpureddy2011s}, and \rtamt~\cite{nickovic2020rtamt}, support the efficient monitoring of \gls{stl} specifications.
Breach and S-TaLiRo target simulation-based testing and falsification, whereas \rtamt supports offline and incremental online \gls{stl} monitoring.
Such tools efficiently execute individual monitors, but scaling to thousands of sources and multiple specifications requires external orchestration, with parallelism limited to distributing entire monitors across workers.

The database community instead provides mature \glspl{spe}, such as Flink~\cite{carbone2015flink,flink} or Spark~\cite{armbrust2018structured}, for continuous queries over data streams~\cite{gulisano2020role}.
\Glspl{spe} decouple logic from execution and provide event-time processing, out-of-order handling, and data and task parallelism, but offer limited formal support for temporal semantics, requiring manual monitor encoding.

In recent years, several approaches have been proposed to bridge the gap between temporal logic monitoring and stream processing, aiming to efficiently evaluate temporal specifications over large data streams.
Among these, dedicated stream-based specification languages and tools, such as \tessla~\cite{convent2018tessla} and RTLola~\cite{faymonville2019streamlab}, support the specification and runtime monitoring of temporal properties over data streams.
However, these approaches typically rely on dedicated languages and monitoring engines, limiting their ability to leverage the efficiency and scalability of established \glspl{spe}.
Other works do target stream processing platforms~\cite{schneider2021scalable,reese2025timelymon,bortolussi2019automatic}, but none offers a general compilation: they distribute existing monitors, rely on engine-specific operators, and many of the existing translations come without a proof that they preserve the semantics (see \Cref{sec:related-work}).

This leaves open our central question: \emph{can \gls{stl} be compiled, with correctness guarantees, into queries built only from standard \gls{spe} operators?}
If so, \gls{stl} could define what a monitor computes, while an \gls{spe} could supply its scalable execution. 
This separation would also let expressiveness and efficient online execution evolve independently, so a first compilation of this kind can open the way to many others.
We answer this question affirmatively.
In particular:
\begin{itemize}[leftmargin=*]
  \item We define an intermediate streaming operator, \emph{Context}, that evaluates a temporal operator, and implement it with two standard \gls{spe} abstractions.
  Context handles out-of-order inputs, watermarks, and per-key evaluation once and for all, with Boolean and robust semantics over piecewise-constant real signals.
  \item We show that Context and Stateless operators implement every bounded-future \gls{stl} operator.
  We prove the compilation correct: soundness, output coverage on each formula evaluation domain, and composability.
  \item We design and realize a tool, called \tempo~\cite{tempoartifact}, that implements the whole framework on Flink, and compare it with \rtamt and \tessla on smart-meter data.
  \tempo achieves higher throughput with fewer CPU resources and, as formula count and complexity grow, remains faster than both baselines.
\end{itemize}

Organization: \Cref{sec:preliminaries} introduces the stream and \gls{stl} models; \Cref{sec:problem-definition,sec:context,sec:stl_ops} connect signals and streams, introduce \emph{Context}, and map \gls{stl} to streaming operators; and \Cref{sec:evaluation,sec:related-work,sec:conclusions} present the evaluation, related work, and conclusions.
Appendices~\ref{app:context-proof} and~\ref{sec:correctness} prove the Context construction and compilation correctness.
\section{Preliminaries}
\label{sec:preliminaries}

\subsubsection*{Stream key concepts.}
We cover only definitions we require; see~\cite{gulisano2020role} for more details.

\begin{definition}[Stream]\label{def:stream}
    Let $\mathcal{D}_1, \dots, \mathcal{D}_N$ be arbitrary attribute domains.
    A \emph{stream} of schema $T$ is a finite sequence of tuples \mbox{$s=u_0\,u_1\,u_2\dots\in T^{*}$}, whose length is not known in advance.
    Each \emph{tuple} $u=\langle\timestamp,\mathsf{attr}_1,\dots,\mathsf{attr}_N\rangle\in T$, where $T=\mathbb{R}_{\ge0}\times\prod_{i=1}^{N}\mathcal{D}_i$ is the \emph{schema}, carries its sensing (event) timestamp $\tau$ and custom attributes $\mathsf{attr}_i\in\mathcal{D}_i$; we write $u.\tau$ and $u.\mathsf{attr}_i$ for the respective fields of $u$.
    We use $\langle\cdot\rangle$ for stream tuples and operator states, and $(\cdot)$ for other tuples, \eg, vectors of streams.
\end{definition}
Tuples may arrive out of timestamp order, and different sources need not produce tuples at the same timestamps~\cite{palyvos2020ananke}.
Event-time progress is tracked by \emph{watermarks}: control records, interleaved with tuples, bounding the timestamps of the tuples still to arrive.

\begin{definition}[Physical stream and watermark]\label{def:watermark}
    A \emph{physical stream} with schema $T$ is a sequence interleaving tuples $u\in T$ with watermark control records $\mathsf{wm}(\tau)$.
    It satisfies:
    \begin{enumerate*}[(i)]
        \item if $\mathsf{wm}(\tau)$ precedes $\mathsf{wm}(\tau')$, then $\tau\le\tau'$; and
        \item every data tuple delivered after $\mathsf{wm}(\tau)$ has timestamp at least $\tau$.
    \end{enumerate*}
    A physical stream emits a $\mathsf{wm}(+\infty)$ when it ends, which means that no tuple is delivered after it.
\end{definition}
\runningexample{Part 2: Physical stream}{
Let $K=\{A,B\}$ identify two meters and let tuples have schema $T=\mathbb{R}_{\ge0}\times\mathbb{R}\times K$, with fields $\langle\timestamp,v,k\rangle$; $A{:}30,4$ abbreviates $\langle30,4,A\rangle$, and $\timestamp$ is measured in minutes.
Each meter's physical stream realizes the same logical input.
To avoid clutter, the $\mathsf{wm}(\tau)$ shown below is the minimum of $A$'s and $B$'s latest watermark values.
As we discuss in \Cref{sec:problem-definition}, the readings are one variable while $A$/$B$ are sources, each with its own signal.
\begin{center}
    \footnotesize
    \begin{tabular}{l cccccccccc}
        \toprule
         arrival & 1 & 2 & 3 & 4 & 5 & 6 & 7 & 8 & 9 & 10 \\
         record & A{:}0,2 & A{:}30,4 & $\mathsf{wm}(30)$ & B{:}60,10 & A{:}60,0 & B{:}30,6 & $\mathsf{wm}(50)$ & A{:}90,8 & B{:}90,3 & $\mathsf{wm}(120)$ \\
         \bottomrule
    \end{tabular}
\end{center}
}

\begin{definition}[Query]\label{def:query}
    A \emph{query} is a directed acyclic graph $Q=(\mathcal V_Q,\mathcal E_Q)$ in which each edge $e\in\mathcal E_Q$ carries a stream of schema $T_e$.
    \emph{Sources} (\ie, nodes without incoming edges) provide the input streams $\vec s$, one per source; \emph{sinks} (\ie, nodes without outgoing edges) receive the output streams $\vec o$, one per sink; all other nodes are \emph{operators}.
    An operator $q$ is a function that maps the streams on its incoming edges to a single output stream of schema $T_q$, carried by all its outgoing edges.
    When $Q$ is executed, each edge is realized as one or more physical streams, each carrying watermark records.
    An operator input watermark, $\omega_{\mathrm{in}}$, is the minimum of the latest watermark received from each of its physical input streams.
    We write $Q(\vec s)=\vec o$ when $Q$, consuming the input streams $\vec s$, produces the output streams $\vec o$.
\end{definition}
We call the stream carried by an edge a \emph{logical stream} (or simply \emph{stream} in the remainder): it collects all tuples of the same schema, possibly coming from several sources, each realized as its own physical stream.
For instance, the readings of all smart meters form one logical stream, while each meter delivers its own readings through a distinct physical stream; tuples carry attributes, such as a meter identifier, that tell sources apart.
\runningexample{Part 3: Query}{
Fix an alert threshold $c=5$.
The query chains three operators: $\mathit{NonZero}$ removes zero-valued readings; $\mathit{Average}$ computes per-meter averages over one-hour windows advancing every \qty{30}{\minute}; and $\mathit{Alert}$ forwards only averages greater than $c$.

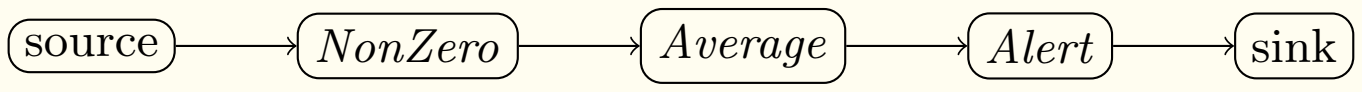
\begin{center}
    \begin{tikzpicture}[
        node distance=8mm,
        every node/.style={font=\small},
        op/.style={draw, rounded corners, inner sep=3pt}
    ]
        \node[op] (src) {source};
        \node[op, right=of src] (nz) {$\mathit{NonZero}$};
        \node[op, right=of nz] (avg) {$\mathit{Average}$};
        \node[op, right=of avg] (alert) {$\mathit{Alert}$};
        \node[op, right=of alert] (sink) {sink};
        \draw[->] (src) -- (nz);
        \draw[->] (nz) -- (avg);
        \draw[->] (avg) -- (alert);
        \draw[->] (alert) -- (sink);
    \end{tikzpicture}
\end{center}
}

\begin{definition}[Stateless operator]\label{def:stateless}
    A \emph{Stateless} operator with input schema $T_{\mathrm{in}}$ and output schema $T_{\mathrm{out}}$ is parameterized by a function $\mathrm{process}: T_{\mathrm{in}} \to T_{\mathrm{out}}^{*}$, applied to each $u_{\mathrm{in}}$ to map $u_{\mathrm{in}}$ to a finite, possibly empty, sequence of tuples, each with timestamp $u_{\mathrm{in}}.\timestamp$, concatenating the results.
        We write $[\,]$ for the empty sequence, $[u_1,\dots,u_n]$ for a sequence of $n$ tuples, and $O\cdot O'$ for the concatenation of sequences $O$ and $O'$.
    It keeps no state: it emits its output immediately and forwards its watermark~$\omega_{\mathrm{in}}$ downstream whenever it advances.
\end{definition}
\runningexample{Part 4: Stateless operators}{
$\mathit{NonZero}$ and $\mathit{Alert}$ are Stateless operators, defined as follows:
\begin{algorithmic}[1]
    \Function{process$_\mathit{NonZero}$}{$u$}
        \State \Return $\mathbf{if}\ u.v=0\ \mathbf{then}\ [\ ]\ \mathbf{else}\ [u]$
    \EndFunction
\end{algorithmic}
\begin{algorithmic}[1]
    \Function{process$_\mathit{Alert}$}{$u$}
        \State \Return $\mathbf{if}\ u.v>c\ \mathbf{then}\ [u]\ \mathbf{else}\ [\ ]$
    \EndFunction
\end{algorithmic}
}

\begin{definition}[Aggregate]\label{def:aggregate}
    An \emph{Aggregate} operator with input schema $T_{\mathrm{in}}$ and output schema $T_{\mathrm{out}}$ is parameterized by a key function $f_{\mathrm{key}}: T_{\mathrm{in}}\to K$, where $K$ is the key domain, and, for a domain of states $\mathcal{W}$, by functions $\mathrm{init}: \mathbb{R}_{\ge0}\times\mathbb{R}_{\ge0}\times K\to\mathcal{W}$, $\mathrm{add}: \mathcal{W}\times T_{\mathrm{in}}\to\mathcal{W}$, and $\mathrm{get}: \mathcal{W}\to T_{\mathrm{out}}^{*}$.
    Aggregate handles its input tuples by considering them in \emph{windows}.
    Windows have size $W_S>0$, advance $W_A>0$, and satisfy $W_A\le W_S$; \ie, they are the intervals $[l,r)=[iW_A,\,iW_A+W_S)$ for $i\in\mathbb{N}$.
    A tuple $u$ belongs to every window such that $u.\timestamp\in[l,r)$.
    Given a stream $s$, a key $k\in K$, and a window $[l,r)$, let $u_1,\dots,u_n$, with $n\ge1$, be the tuples of $s$ with key $k$ that belong to $[l,r)$.
    Let $\gamma_0=\mathrm{init}(l,r,k)$ and $\gamma_j=\mathrm{add}(\gamma_{j-1},u_j)$ for $1\le j\le n$. The state of $k$ in $[l,r)$ is $\gamma^k_{[l,r)}=\gamma_n$ and its output is $o^k_{[l,r)}=\mathrm{get}(\gamma_n)$, where $o^k_{[l,r)}$ must contain only tuples with timestamps in $[l,r)$ and is output (\ie, sent through its physical output streams) once the Aggregate watermark is at least $r$.
    Completed windows are output in increasing order of $l$, and each monotone watermark is emitted only after every output with a smaller timestamp.
\end{definition}
\runningexample{Part 5: Aggregate operator}{
$\mathit{Average}$ uses $W_S=60$, $W_A=30$, and $f_{\mathrm{key}}(u)=u.k$, $k \in K=\{A, B\}$.
For each key $k$ and window $[l,r)$, it maintains $\gamma =\langle l,k,\mathsf{sum},n\rangle$:
\begin{algorithmic}[1]
    \Function{init}{$l,r,k$}
        \State \Return $\langle l,k,0,0\rangle$
    \EndFunction
\end{algorithmic}

\begin{algorithmic}[1]  
    \Function{add}{$\gamma,u$}
        \State $\gamma.\mathsf{sum}\gets \gamma.\mathsf{sum}+u.v$
        \State $\gamma.n\gets \gamma.n+1$
        \State \Return $\gamma$
    \EndFunction
\end{algorithmic}

\begin{algorithmic}[1]
    \Function{get}{$\gamma$}
        \State \Return $[\langle \gamma.l,\gamma.\mathsf{sum}/\gamma.n,\gamma.k\rangle]$
    \EndFunction
\end{algorithmic}
At $\mathsf{wm}(120)$, the Aggregate closes  $[0,60)$, $[30,90)$ and $[60,120)$ in start-time order and emits averages $3$, $4$, and $8$ for $A$, and $6$, $8$ and $6.5$ for $B$, respectively. 
}

\subsubsection*{\Acrshort{stl} key concepts.}
\Gls{stl}~\cite{maler2004monitoring} specifies temporal properties of real-valued signals over dense time.
Besides the Boolean semantics (whether a signal satisfies a formula), \gls{stl} has a quantitative semantics~\cite{donze2010robust}, or robustness, which also measures how strongly the formula is satisfied or violated.

\begin{definition}[Signal]\label{def:signal}
    A \emph{signal} is a function $x$ from a subset of $\mathbb{R}_{\ge0}$, its \emph{time domain}, written $\dom x$, to a \emph{value domain} $\mathcal{X}\subseteq\overline{\mathbb{R}}=\mathbb{R}\cup\{-\infty,+\infty\}$.
    A \emph{trace} $w=(x_1,\dots,x_n)$ is a tuple of signals, $x_i$ being the signal of variable $x_i$, with domain $\dom w=\bigcap_i\dom x_i$.
\end{definition} 

\begin{definition}[\Gls{stl} syntax]\label{def:stl-syntax}
    \Gls{stl} formulae are generated by the grammar
    \begin{equation*}
        \varphi ::= \top \;\mid\; x_i \bowtie c \;\mid\; \neg\varphi \;\mid\; \varphi_1\wedge\varphi_2 \;\mid\; \varphi_1\,U_I\,\varphi_2
    \end{equation*}
    where $\top$ is the constant true, $x_i$ is a signal variable, ${\bowtie}\in\{>,\ge,<,\le\}$, $c\in\mathbb{R}$, $U_I$ is the \emph{Until} operator, and $I=[a,b]$ is a bounded interval with $0\le a<b<+\infty$.
    Operators \emph{Eventually} and \emph{Globally} are $\Diamond_I\varphi\equiv\top\,U_I\,\varphi$ and $\Box_I\varphi\equiv\neg\Diamond_I\neg\varphi$.
\end{definition}
Temporal operators look into the future, so a formula can only be evaluated where the trace is defined up to its \emph{horizon}: $\horizon{\top}=\horizon{x_i\bowtie c}=0$, $\horizon{\neg\varphi}=\horizon{\varphi}$, $\horizon{\varphi\wedge\psi}=\max(\horizon{\varphi},\horizon{\psi})$, and $\horizon{\varphi\,U_{[a,b]}\,\psi}=b+\max(\horizon{\varphi},\horizon{\psi})$; its \emph{evaluation domain} over $w$ is $\Dom_\varphi(w)=\{t\in\mathbb{R}_{\ge0}\mid[t,t+\horizon{\varphi}]\subseteq\dom w\}$.
We consider only such bounded future-time operators: adding bounded past-time operators would not change the expressive power, since every bounded past-time formula has a future-time equivalent, up to a time shift~\cite{maler2007synthesizing}.
\begin{definition}[\gls{stl} semantics]\label{def:stl-semantics}
    Let $w$ be a trace and $t\in\Dom_\varphi(w)$.
    The \emph{quantitative semantics} $\rho(\varphi,w,t)\in\overline{\mathbb{R}}$ is defined inductively by
    \begin{align*}
        \rho(\top,w,t) &= +\infty\\
        \rho(x_i\bowtie c,w,t) &=
        \begin{cases}
            x_i(t)-c &\text{ if } {\bowtie}\in\{>,\ge\},\\
            c-x_i(t) &\text{ if } {\bowtie}\in\{<,\le\}
        \end{cases}\\
        \rho(\neg\varphi,w,t) &= -\rho(\varphi,w,t)\\
        \rho(\varphi\wedge\psi,w,t) &= \min\bigl(\rho(\varphi,w,t),\,\rho(\psi,w,t)\bigr)\\
        \rho(\varphi\,U_{[a,b]}\,\psi,w,t) &= \sup_{t'\in[t+a,t+b]}\min\bigl(\rho(\psi,w,t'),\,\inf_{t''\in[t,t']}\rho(\varphi,w,t'')\bigr)
    \end{align*}     
    The \emph{Boolean semantics} $\chi(\varphi,w,t)\in\{\top,\bot\}$, $\bot$ being false, is defined by the same rules, with $\top$, $\neg$, $\wedge$, $\bigvee$, and $\bigwedge$ in place of $+\infty$, $-$, $\min$, $\sup$, and $\inf$, except for predicates: $\chi(x_i\bowtie c,w,t)=\top$ iff $x_i(t)\bowtie c$.
    Full semantics is included in Appendix~\ref{sec:correctness}.
\end{definition}
A nonzero robustness determines the verdict: $\rho(\varphi,w,t)>0$ implies $\chi(\varphi,w,t)=\top$, while $\rho(\varphi,w,t)<0$ implies $\chi(\varphi,w,t)=\bot$; at $x_i(t)=0$, $x_i\ge0$ and $x_i>0$ both have robustness $0$ and are distinguished only by $\chi$.
\section{Signals and streams: representation and assumptions}
\label{sec:problem-definition}
\begin{figure}[t]
    \centering
    \begin{tikzpicture}[font=\small, >=stealth]
        \node (s) at (0,0)    {$\vec s$};
        \node (o) at (6,0)    {$o$};
        \node (w) at (0,-1) {$w$};
        \node (r) at (6,-1) {$\llbracket o\rrbracket\ =\ \rho(\varphi,w)\ \text{on}\ \Dom_\varphi(w)$};
        \draw[->] (s) -- node[above] {execute $Q_\varphi$ on the \acrshort{spe}} (o);
        \draw[->] (s) -- node[left]  {$\llbracket\cdot\rrbracket$} (w);
        \draw[->] (o) -- node[right] {$\llbracket\cdot\rrbracket$} (r);
        \draw[->] (w) -- node[above] {apply $\rho(\varphi,\cdot)$} (r.west);
        \node[gray, anchor=east] at (-0.9,0)    {\scriptsize stream instances};
        \node[gray, anchor=east] at (-0.9,-1) {\scriptsize signals};
    \end{tikzpicture}
    \caption{
        Reading the output of $Q_\varphi$ as a signal must give the \gls{stl} semantics of the input signals on $\Dom_\varphi(w)=[T_0,\,T_1-\horizon{\varphi}]$, where $[T_0,T_1]$ is the interval on which all inputs are defined (\Cref{thm:correctness}) and $\horizon{\varphi}$ is the horizon of $\varphi$; the same holds for the Boolean semantics $\chi$.
    }
    \label{fig:correctness}
\end{figure}
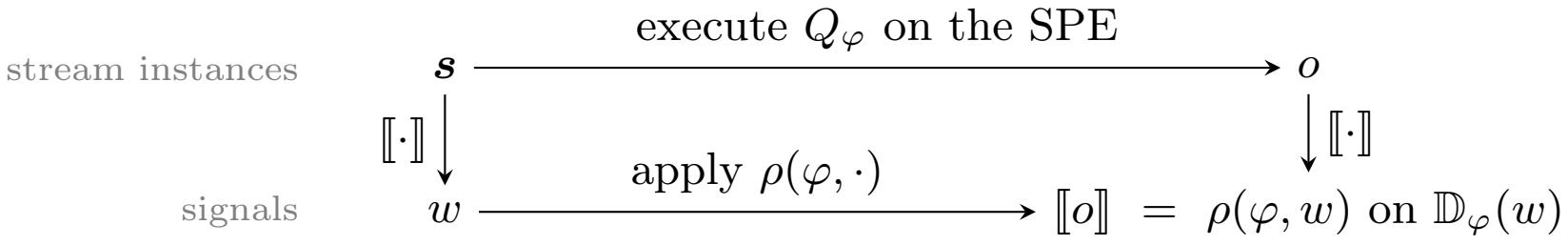

We want to show formally that each \gls{stl} formula $\varphi$ can be mapped to a query $Q_\varphi$ that computes its semantics (\Cref{fig:correctness}, made precise in \Cref{sec:compilation-correctness}).
We must therefore relate streams and signals. 
Since not every stream denotes a signal, we state the assumptions under which it does and define its denotation.

A trace has one signal per variable of a formula, and the same formula is monitored for many sources (\eg, meters).
Two sources producing values for the same variable define two \emph{stream instances}, whose tuples can share a logical stream and are distinguished by their identifying attributes.
Every logical stream carrying such instances has a schema with at least the fields $\langle\timestamp,v,\mathsf{attr}_2,\dots,\mathsf{attr}_N\rangle$, where, for compact notation, $v$ denotes $\mathsf{attr}_1$, the value; any numeric attribute could take this role. The other attributes, or a subset of them, identify the monitored source, trace, or query.
The key function $f_{\mathrm{key}}$ selects the identifying attributes shared by corresponding operator inputs and partitions each input into instances. 
We bridge signals and streams as follows: given a logical stream $s$ and key $k$, the corresponding instance stream is $s^k=\{u\in s\mid f_{\mathrm{key}}(u)=k\}$.

We consider piecewise-constant signals, Boolean- or real-valued, each represented by the stream of its timestamped values. To ensure that streams represent such signals, we make the following mild assumptions:
\begin{enumerate}[label=A\arabic*., ref=A\arabic*, leftmargin=*]
        \item\label{item:assumption-grid} Timestamps have a finite resolution $\delta>0$:
    tuple timestamps and the bounds $a,b$ of temporal operators lie in $\delta\mathbb{N}=\{n\delta\mid n\in\mathbb{N}\}$.
    Hence every bounded interval contains finitely many representable timestamps, and distinct timestamps differ by at least $\delta$.
    \item\label{item:assumption-unique} Timestamps are unique within each signal instance stream, \ie, $\forall\, u_i,u_j\in s^k,\ i\neq j\implies u_i.\timestamp\neq u_j.\timestamp$.
    \item\label{item:assumption-bound} Two tuples of a signal instance stream are \emph{consecutive} if no tuple of that instance exists with a timestamp strictly between theirs.
    There is a finite common bound $\Delta_{\max}>0$ such that the distance $u_j.\tau-u_i.\tau$ between consecutive tuples $u_i,u_j$ with $u_i.\tau<u_j.\tau$ is at most $\Delta_{\max}$ in every signal instance.
    $\Delta_{\max}$ is a known property of the sources, given to \tempo, \eg, the longest time a meter can go without sending a reading.
\end{enumerate}

\paragraph{Denotation.}
The function $\den{\cdot}$ maps each instance stream to the signal it represents. 
By \ref{item:assumption-unique}, timestamps totally order the tuples of $s^k$; by \ref{item:assumption-grid}, every bounded interval contains finitely many tuples.
We write $\langle\tau,v\rangle$ for a tuple, leaving the identifying attributes implicit.
For an instance stream $s^k$ and $t\in\mathbb{R}_{\ge0}$, let $u^k_t$ be the tuple of $s^k$ with the largest timestamp at most $t$ and $\val(s^k,t)=u^k_t.v$, both undefined if no tuple has timestamp at most $t$; $\tau_{\min}(s^k)$ and $\tau_{\max}(s^k)$ are the smallest and largest timestamps of a nonempty $s^k$.

\begin{definition}[Denotation]
    \label{def:denotation}
    The \emph{denotation} $\den{s^k}$ of a nonempty instance stream $s^k$ is the signal with domain $\dom\den{s^k}=[\tau_{\min}(s^k),\tau_{\max}(s^k)]$ defined by $\den{s^k}(t)=\val(s^k,t)$.
    The empty stream denotes the signal with empty domain.
    Let $\{k_1,\dots, k_m\}$ be the set of keys appearing in stream $s$.
    We write $\vec s=(s^{k_1},\dots,s^{k_m})$ and $\den{\vec s}=(\den{s^{k_1}},\dots,\den{s^{k_m}})$.
\end{definition}
Note that, unlike $\den{s^k}$, $\val(s^k,t)$ is also defined for $t>\tau_{\max}(s^k)$.
The semantics is in dense time: signals are defined on real intervals, and the temporal operators take suprema and infima over dense intervals
(\Cref{def:stl-semantics}).
As is standard in \gls{stl} monitoring~\cite{maler2004monitoring}, the samples only fix where values may change, and $\delta$ is just the resolution of their timestamps;
\eg, readings at $0$, $7\delta$, and $9\delta$ satisfy \ref{item:assumption-grid}.
Signals are piecewise constant, each value holding from its timestamp until the next.
Hence, for $t_1\le t_2$ in $\dom\den{s^k}$, the set of its values $\den{s^k}([t_1,t_2])=\{\den{s^k}(t)\mid t\in[t_1,t_2]\}$ satisfies
\begin{equation}
    \label{eq:values}
    \den{s^k}([t_1,t_2])=\{\val(s^k,t_1)\}\cup\{u.v\mid u\in s^k,\ t_1<u.\timestamp\le t_2\},
\end{equation}
a finite set; hence infima and suprema of $\den{s^k}$ over closed intervals are minima and maxima.
The denotation is not injective, so correctness is stated on denoted signals, not on the emitted tuples.
\section{Context as an intermediate operator}
\label{sec:context}
To generalize our findings, we introduce an intermediate operator, \emph{Context}, which, by composing Stateless and Aggregate, can host any \gls{stl} operator and decouples semantics from implementation.
Thus, the \gls{stl} mappings of \Cref{sec:stl_ops} can be developed and proved correct independently.
An \gls{stl} mapping supplies an evaluation function $\ctxfn$ that computes the output at one time point, an \emph{anchor}, from a bounded portion of its inputs; Context chooses the anchors, provides the required tuples, and emits each result once no later arrival can change it.

\paragraph{Setting.}
Context has one input, $\mathcal I=\{\varphi\}$, or two, $\mathcal I=\{\varphi,\psi\}$; input $i\in\mathcal I$ is a logical stream $s_i$, and the inputs satisfy \ref{item:assumption-grid}--\ref{item:assumption-bound} with gap bound $\Delta_{\max}$.
Like Aggregate, Context handles keys independently: for a key $k$, $s_i^k$ denotes the instance stream of $s_i$ (\Cref{sec:problem-definition}), and $s_{\mathcal I}^k=\bigcup_{i\in\mathcal I}s_i^k$; a single Context thus evaluates its operator for all sources at once, one instance per key.
By \ref{item:assumption-unique}, the tuples of $s_i^k$ have pairwise distinct timestamps.
As the input role $i$ is not in the key, the construction tags each tuple with its input when merging the inputs.

\paragraph{Anchors.}
Consider an Until $\varphi\,U_{[a,b]}\,\psi$: its value at time $t$ depends on $\psi$ over $[t+a,t+b]$ and on $\varphi$ over $[t,t+b]$ (\Cref{sec:preliminaries}).
As $t$ grows, the input values at $t$ and $t+a$, and the input timestamps in $(t,t+b]$, change only when $t$, $t+a$, or $t+b$ reaches an input timestamp $u.\tau$, \ie, at $t=u.\tau-d$ with $d\in\{0,a,b\}$: these are exactly the times at which an input tuple enters the window $[t+a,t+b]$ ($d=b$), becomes its left end, so that the value preceding it leaves the window ($d=a$), or is reached by $t$ ($d=0$).
These times need not be input timestamps, so the output may have to change where no input tuple occurs (see Running Example, Part~6).

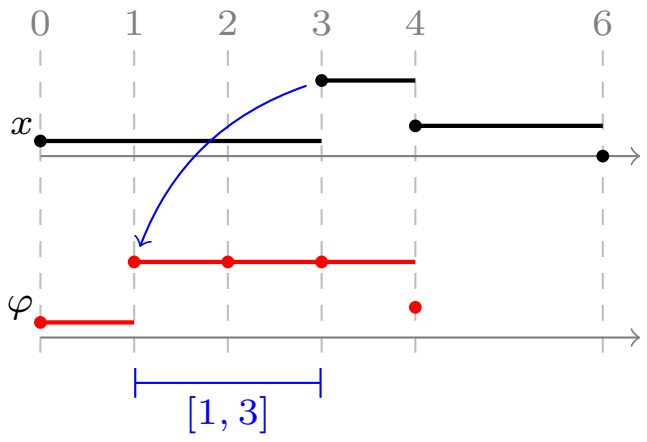
\begin{wrapfigure}{r}{0.46\textwidth}
    \vspace{-20pt}
    \centering
    \begin{tikzpicture}[x=0.62cm,y=0.1cm,font=\scriptsize]
        \foreach \t in {0,1,2,3,4,6} {\draw[gray!50,dashed] (\t,-1) -- (\t,19); \node[gray] at (\t,20.8) {$\t$};}
        \begin{scope}[shift={(0,12)}]
        \draw[->,gray] (0,0) -- (6.4,0);
        \draw[thick] (0,1) -- (3,1) (3,5) -- (4,5) (4,2) -- (6,2);
        \foreach \t/\v in {0/1,3/5,4/2,6/0} \fill (\t,\v) circle (1.2pt);
        \node[left,inner sep=1pt] at (0,2) {$x$};
        \end{scope}
        \draw[->,gray] (0,0) -- (6.4,0);
        \draw[thick,red] (0,1) -- (1,1) (1,5) -- (4,5);
        \foreach \t/\v in {0/1,1/5,2/5,3/5,4/2} \fill[red] (\t,\v) circle (1.2pt);
        \node[left,inner sep=1pt] at (0,2) {$\varphi$};
        \draw[->,blue,shorten >=3pt,shorten <=3pt] (3,17) to[bend right=25] (1,5);
        \draw[|-|,blue] (1,-3) -- node[below=-1pt]{$[1,3]$} (3,-3);
    \end{tikzpicture}
    \vspace{-6pt}
    \caption{
        Anchors (dashed) of $\varphi=\Diamond_{[0,2]}(x>0)$: its robustness changes at anchor $1$, when the reading $5$ at $3$ enters the window $[1,3]$.
    }
    \label{fig:anchors}
    \vspace{-14pt}
\end{wrapfigure}
Given an interval $I=[a,b]$, the \emph{anchors} of key $k$ are $A_k=\{\max(0,\,u.\tau-d)\mid u\in s_{\mathcal I}^k,\ d\in\{0,a,b\}\}$; a time $u.\tau-d<0$ is replaced by $0$, the earliest time at which an output can be defined.
Anchors are timestamps;\footnote{By \ref{item:assumption-grid}, $a$ and $b$ are grid points, so anchors, like timestamps, are representable.} for $a=b=0$, they are the input timestamps.
\Cref{fig:anchors} shows an example: for $x$ with tuples $\langle0,1\rangle$, $\langle3,5\rangle$, $\langle4,2\rangle$, $\langle6,0\rangle$, and formula $\varphi=\Diamond_{[0,2]}(x>0)$, with $H(\varphi)=2$;
the robustness of $\varphi$ at $t$ is the maximum of $x$ over $[t,t+2]$; it changes at the anchor $1=3-2$, although no tuple has timestamp $1$. 
Between two consecutive anchors, the semantics of the \gls{stl} operators is constant wherever it is defined, and its domain starts and ends at anchors (Appendix~\ref{sec:correctness}).
Hence Context lets $\ctxfn$ compute the output once at each anchor $\theta$, and the piecewise-constant interpretation (\Cref{sec:problem-definition}) extends it up to the next output tuple.
In particular, $\ctxfn$ needs neither the next anchor nor any marker, and the last anchor is processed like the others.

\paragraph{Views.}
To compute the output at $\theta$, $\ctxfn$ needs three kinds of tuples of each input $i$.
First, the latest tuple of $s_i^k$ at or before $\theta$.
Second, the tuples with timestamps in $(\theta,\theta+b]$, since the output depends on the inputs up to $\theta+b$.
Third, a stream denotes a signal only up to its last timestamp, so an input is defined up to $\theta+b$ iff it has a tuple at or after $\theta+b$.
The view contains the first such tuple; if it is later than $\theta+b$, its value is not used.
Accordingly, the \emph{view} of input $i$ at $\theta$ is $C_i^k(\theta)=\{\max s_i^k|_{[0,\theta]}\}\cup s_i^k|_{(\theta,\theta+b]}\cup\{\min s_i^k|_{[\theta+b,\infty)}\}$, where, for an interval $J$, $s|_J=\{u\in s\mid u.\tau\in J\}$, extrema are taken by timestamp, and the extremum of an empty set is omitted (so views may be empty).
Views are passed to $\ctxfn$ indexed by input, so that a binary operator distinguishes $s_\varphi$ from $s_\psi$ tuples: $C^k(\theta)=\bigl(C_i^k(\theta)\bigr)_{i\in\mathcal I}$.

\paragraph{Guarded evaluation functions.}
An \gls{stl} operator with interval $[a,b]$ is undefined at $\theta$ if one of its inputs is undefined somewhere on $[\theta+a,\theta+b]$.
We call an anchor $\theta$ \emph{productive} if every input is defined on $[\theta+a,\theta+b]$, \ie, for every $i\in\mathcal I$, $s_i^k$ has a tuple with timestamp at most $\theta+a$ and one with timestamp at least $\theta+b$.
Nonproductive anchors occur only in an initial prefix, where $\theta+a$ precedes the first tuple of some input, and in a final suffix, where $\theta+b$ follows the last tuple of some input (all anchors are nonproductive if some input is empty).
We require $\ctxfn$ to produce no output on them: it is \emph{guarded} if it returns $[\,]$ unless, for every $i\in\mathcal I$, the view it receives for input $i$ contains a tuple with timestamp at most $\theta+a$ and one with timestamp at least $\theta+b$ (on the views of the complete inputs, this holds iff $\theta$ is productive).
Guardedness lets Context use bounded windows: where the guard fails, a view may span unbounded time (an input may end long before $\theta$ or start long after $\theta+b$), but $\ctxfn$ emits nothing there.
All evaluation functions of \Cref{sec:op-context} are guarded, since each requires its inputs wherever it reads them, including on $[\theta+a,\theta+b]$.

\begin{definition}[Context operator]
\label{def:context}
    A \emph{Context} operator consumes a stream $s_\varphi$ and, optionally, a second stream $s_\psi$, both with an input schema $T_{\mathrm{in}}$ satisfying the representation of \Cref{sec:problem-definition}.
    Let $K$ be the product of the domains of the identifying attributes selected by the key projection $f_{\mathrm{key}}:T_{\mathrm{in}}\to K$, and let $T_{\mathrm{out}}$ be the schema of the timestamped tuples returned by $\ctxfn$, excluding those attributes.
    Context is parameterized by the temporal-interval bounds $a,b$, with $0\le a<b$ or $a=b=0$; the key projection; and a guarded evaluation function $\ctxfn: \mathbb{R}_{\ge0}\times(2^{T_{\mathrm{in}}})^{\mathcal I} \to (T_{\mathrm{out}})^*$, which returns either the empty sequence or a single tuple with timestamp $\theta$.
    It produces a stream whose schema adds the identifying attributes selected by $f_{\mathrm{key}}$ to $T_{\mathrm{out}}$: for every tuple returned for key $k$, Context reinserts the corresponding values in their schema positions; we write $\operatorname{attach}_k(O)$ for this pointwise operation on a sequence $O$, preserving its order.
    The \emph{output} for key $k$ is the concatenation:
    \begin{equation}
        \label{eq:context-output}
        o^k=O_{\theta_1}\cdot O_{\theta_2}\dots O_{\theta_m},\qquad O_\theta=\operatorname{attach}_k\bigl(\ctxfn(\theta,C^k(\theta))\bigr),
    \end{equation}
    where $\theta_1<\dots<\theta_m$ are the anchors of $A_k$, and anchors and views are computed on the complete inputs.
    While the inputs arrive, Context emits, for every key $k$, the tuples of $o^k$ in timestamp order, each exactly once, and no other tuple; its output watermarks are valid (\Cref{def:watermark}) and become $+\infty$ once $\omega_{\mathrm{in}}$ does.
\end{definition}

Context mappings of non-temporal \gls{stl} operators use $a=b=0$; temporal operators use the non-singular bounds $a<b$ of their interval.
Distinct anchors give distinct timestamps, so $o^k$ has pairwise distinct timestamps, in increasing order.
Since the inputs are finite and every physical stream ends with $\mathsf{wm}(+\infty)$ (\Cref{def:watermark}), Context eventually emits all of $o^k$; since it emits no other tuple, every verdict emitted while the inputs are still arriving is final.

\paragraph{Implementation.}
Tuples may arrive out of timestamp order, so anchors and views computed so far may still change until the input watermark $\omega_{\mathrm{in}}$ passes them.
To implement Context with an Aggregate over fixed-size windows, we rely on guardedness: by \ref{item:assumption-bound}, wherever $\ctxfn$ may produce output, the views lie within $\Delta_{\max}$ of $[\theta,\theta+b]$.
Let $B$ be the least positive multiple of $\delta$ with $B\ge\Delta_{\max}$.
The Aggregate advances by $W_A=B$ and uses windows of size $W_S=b+3B$.
The initial window owns $\Omega_0=[0,2B)$, while windows starting at $l>0$ own $\Omega_l=[l+B,l+2B)$; these regions partition nonnegative time. The overlap between windows ensures that each window contains the complete view of every productive anchor it owns, while unique ownership prevents duplicate processing.
Our construction thus emits the result at $\theta$ once $\omega_{\mathrm{in}}\ge\theta+b+3B$, when it is final since its view lies before $\theta+b+\Delta_{\max}\le\theta+b+B$, without waiting for its inputs to end.

\begin{theorem}[Context from Stateless and Aggregate]
\label{thm:context-implementation}
    Let $o^k$ be the output~\eqref{eq:context-output} of a Context with $n\in\{1,2\}$ inputs, computed on the complete inputs.
    The construction of Appendix~\ref{app:context-proof} ($n$ Stateless operators and one Aggregate) emits, per key $k$, only tuples of $o^k$, each at most once and in increasing timestamp order, and emits each one with timestamp $\tau$ once $\omega_{\mathrm{in}}\ge\tau+b+3B$.
    Its output watermarks are valid and reach $+\infty$ with $\omega_{\mathrm{in}}$, so it implements Context (\Cref{def:context}).
\end{theorem}

The Stateless operators tag tuples with their input, preserving timestamps and watermarks.
The Aggregate window overlap contains each productive anchor view, and disjoint ownership makes $\mathrm{get}$ process each anchor once, in order, advancing the watermark only to the owned region end (Appendix~\ref{app:context-proof}).
\section{Streaming \acrshort{stl} operators and their correctness}
\label{sec:stl_ops}
We show that \gls{stl} formulae can be monitored by queries built from Stateless and Context operators.
A formula $\varphi$ is compiled into a query $Q_\varphi$ mirroring its syntax tree: every node implements one \gls{stl} operator and consumes the output streams of its subformula nodes.
\Cref{sec:semantics} lifts the pointwise semantics of \Cref{sec:preliminaries} to signals, \Cref{sec:mappings} maps each operator to a Stateless or a Context operator, and \Cref{sec:compilation-correctness} explains formulae compilation and asserts that the query computes the semantics (\Cref{thm:correctness}), \ie, that the diagram of \Cref{fig:correctness} commutes; Appendix~\ref{sec:correctness} contains the proofs.

As in \Cref{sec:problem-definition,sec:context}, every operator handles keys independently, so we fix one key, \ie, one source $k$, and identify each stream with its tuples of that key: $s_i$ stands for the instance stream $s_i^k$ of variable $x_i$, $w$ for the trace $w^k$ of source $k$, and $o$ for the output instance $o^k$.
Every result below holds for every key, so the query monitors the formula for all sources at once.
Input streams carry real values.
The operators output values in $V_\chi=\{-\infty,+\infty\}$ for the Boolean semantics $\chi$, with $\top$ and $\bot$ encoded as $+\infty$ and $-\infty$, and in $V_\rho=\Rext$ for the quantitative semantics $\rho$; we write $\chi(\varphi,w)$ for the signal $t\mapsto\chi(\varphi,w,t)$ under this encoding.
On $V_\chi$, $\wedge$, $\vee$, and $\neg$ are $\min$, $\max$, and $-$, and $\bigwedge$ and $\bigvee$ over an interval are $\inf$ and $\sup$; hence the encoded $\chi$ satisfies the rules of $\rho$ in \Cref{def:stl-semantics}, except for predicates, where $\chi(x_i\bowtie c,w,t)$ is $+\infty$ if $x_i(t)\bowtie c$ and $-\infty$ otherwise.
We give definitions, statements, and proofs for $\rho$; those for $\chi$ follow by replacing $\rho$ with $\chi$.

\subsection{\Acrshort{stl} 
\label{sec:semantics}
operators as signal transformers}
Streams denote signals with a bounded time domain (\Cref{def:denotation}), so the value of a formula at $t$ is defined only if the signals are defined where it reads them from $t$.
We thus view each operator as a transformer of signals: Until reads its left operand on $[t,t+b]$ and its right operand on $[t+a,t+b]$, Eventually and Globally read their operand on $[t+a,t+b]$, and the other operators read their operands at $t$.

\begin{definition}[Signal semantics]
    \label{def:signal-semantics}
    For a trace $w$, the signal $\rho(\varphi,w)$ is defined inductively: $\rho(\top,w)$ is $+\infty$ on $\mathbb{R}_{\ge0}$; otherwise, $\rho(\varphi,w)$ is defined at $t$ iff the signals of the operands of the root operator of $\varphi$ are defined wherever it reads them, and then its value is given by \Cref{def:stl-semantics}; likewise for $\chi$.
\end{definition}
Every $t$ in the evaluation domain $\Dom_\varphi(w)$ (\Cref{sec:preliminaries}) is in $\dom\rho(\varphi,w)$, since every operator reads its operands within $[t,t+\horizon{\varphi}]\subseteq\dom w$, where $\horizon{\varphi}$ is the horizon of $\varphi$.
For signals $x,x'$, we write $x\restr x'$, and say that $x$ is a \emph{restriction} of $x'$, if $\dom x\subseteq\dom x'$ and $x(t)=x'(t)$ for every $t\in\dom x$.

\subsection{Operator Mappings}
\label{sec:mappings}

\subsubsection{Stateless mappings.}
\label{sec:op-stateless}
True, Threshold, and Negation are evaluated pointwise, by a Stateless that emits, for every tuple $u$, one tuple with the same timestamp:
\begin{align*}
    \mathrm{process}(u)&=[\langle u.\tau,h(u.v)\rangle],\quad\text{where} &
    h(v)=
    \begin{cases}
        +\infty & \text{for True},\\
        g_{\bowtie c}(v) & \text{for Threshold $x\bowtie c$},\\
        -v & \text{for Negation},
    \end{cases}
\end{align*}
and $g_{\bowtie c}(v)$ is the value of $x\bowtie c$ when $x$ has value $v$ (\Cref{def:stl-semantics}): for $\rho$, $v-c$ if ${\bowtie}\in\{>,\ge\}$ and $c-v$ otherwise; for $\chi$, $+\infty$ if $v\bowtie c$ and $-\infty$ otherwise.
Since the input is piecewise constant, so is the output, with the same timestamps.
Threshold is the only mapping that depends on the semantics, through $g_{\bowtie c}$; all the other mappings are the same for $\rho$ and $\chi$.
Like Context, these mappings preserve the key: their tuples omit the identifying attributes, and $\operatorname{attach}_{f_{\mathrm{key}}(u)}$ (\Cref{def:context}) is implicitly applied to each returned sequence.

\subsubsection{Context-based mappings.}
\label{sec:op-context}
Conjunction, Until, Eventually, and Globally are mapped to a Context (\Cref{def:context}) with bounds $a=b=0$ for Conjunction and $a,b$ for the temporal operators; we write $\ctxfn_\wedge$, $\ctxfn_U$, and $\ctxfn_{\Diamond/\Box}$ for their evaluation functions.
The inputs are named after the operands: $\mathcal I=\{\varphi,\psi\}$ (left and right) for Conjunction and Until, and $\mathcal I=\{\varphi\}$ for Eventually and Globally.
At an anchor $\theta$, $\ctxfn$ receives the views $C=(C_i)_{i\in\mathcal I}$, where we write $C_i$ for $C_i(\theta)$ (\Cref{sec:context}, for the fixed key): the latest tuple of input $i$ at or before $\theta$, its tuples in $(\theta,\theta+b]$, and its first tuple at or after $\theta+b$.
The evaluation functions observe their argument through the following, where $i\in\mathcal I$ is an input (\eg, $\covers_\varphi$ refers to input $\varphi$):
\begin{align*}
    \val(i,\eta)&=\val(C_i,\eta),\quad\text{the value of input $i$ at $\eta$},\\
    \covers_i(\eta_1,\eta_2)&\iff\text{$C_i$ has a tuple at or before $\eta_1$ and one at or after $\eta_2$},\\
    \tsf(\eta_1,\eta_2)&=\{u.\tau\mid i\in\mathcal I,\ u\in C_i,\ \eta_1<u.\tau\le\eta_2\}.
\end{align*}

For $\theta\le\eta_1\le\eta_2\le\theta+b$, these coincide with the same quantities on the complete inputs; in particular, $\covers_i(\eta_1,\eta_2)$ holds iff input $i$ is defined on $[\eta_1,\eta_2]$.
Every evaluation function below returns $[\,]$ unless, by $\covers_i$, each input is defined where the operator reads it at $\theta$ (\Cref{sec:semantics}), and otherwise a single tuple at $\theta$, with the value of the operator at $\theta$.
Each input is thus required at least on $[\theta+a,\theta+b]$, so this guard implies the one of \Cref{sec:context}: the evaluation functions are guarded and, by \Cref{thm:context-implementation}, run on Stateless and Aggregate.

\paragraph{Conjunction.}
Since $a=b=0$, the anchors are the input timestamps, and $\ctxfn_\wedge$ returns the minimum of the inputs at $\theta$:
\begin{stlalgorithm}
    \Function{$\ctxfn_\wedge$}{$\theta,C$}
        \State \Return \algorithmicif\ $\covers_\varphi(\theta,\theta)\wedge\covers_\psi(\theta,\theta)$ \algorithmicthen\  $[\langle\theta,\min(\val(\varphi,\theta),\val(\psi,\theta))\rangle]$ \algorithmicelse\  $[\,]$
    \EndFunction
\end{stlalgorithm}
The guard requires a tuple at or after $\theta$, not only one at or before $\theta$: an input that has ended would otherwise keep contributing its last value beyond its domain.

\paragraph{Until.}
The value of $\varphi\,U_{[a,b]}\,\psi$ at $\theta$ is a supremum over the dense interval $[\theta+a,\theta+b]$, but both inputs are constant between consecutive points of $E=\{\theta,\theta+a\}\cup\tsf(\theta,\theta+b)$, and from the last one up to $\theta+b$; hence it suffices to evaluate the inputs on $E$ (\Cref{lem:witnesses}).
Scanning $E$ in increasing order, $p$ holds the minimum of $\varphi$ since $\theta$, and $m$ the best witness found so far in $[\theta+a,\theta+b]$:
\begin{stlalgorithm}
    \Function{$\ctxfn_{U}$}{$\theta,C$}
        \State \algorithmicif\ \textbf{not} ($\covers_\varphi(\theta,\theta+b)$ \textbf{and} $\covers_\psi(\theta+a,\theta+b)$) \algorithmicthen\ \Return $[\,]$
        \State $E\gets\{\theta,\theta+a\}\cup\tsf(\theta,\theta+b)$
        \State $p\gets+\infty$;\ \ $m\gets-\infty$
        \ForAll{$\eta\in E$ in increasing order}
            \State $p\gets\min(p,\val(\varphi,\eta))$
            \State \algorithmicif\ $\eta\ge\theta+a$ \algorithmicthen\ $m\gets\max(m,\min(\val(\psi,\eta),p))$
        \EndFor
        \State \Return $[\langle\theta,m\rangle]$
    \EndFunction
\end{stlalgorithm}
$E$ contains $\theta+b$ whenever an input has a tuple there; since $[\theta+a,\theta+b]$ is closed, such a tuple of $\psi$ is a valid witness.

\paragraph{Eventually and Globally.}
Although they can be compiled through their definitions $\top\,U_{[a,b]}\,\varphi$ and $\neg\Diamond_{[a,b]}\neg\varphi$, our implementation maps each directly to a one-input Context whose evaluation function returns their semantics: the maximum (for $\Diamond_{[a,b]}\varphi$) or minimum (for $\Box_{[a,b]}\varphi$) of $\varphi$ over $[\theta+a,\theta+b]$, attained at $\theta+a$ or at an input timestamp in $(\theta+a,\theta+b]$; below, $\mathit{opt}$ is $\max$ for Eventually and $\min$ for Globally:
\begin{stlalgorithm}
    \Function{$\ctxfn_{\Diamond/\Box}$}{$\theta,C$}
        \State \algorithmicif\ \textbf{not} $\covers_\varphi(\theta+a,\theta+b)$ \algorithmicthen\ \Return $[\,]$
        \State $E\gets\{\theta+a\}\cup\tsf(\theta+a,\theta+b)$
        \State \Return $[\langle\theta,\mathit{opt}\{\val(\varphi,\eta)\mid\eta\in E\}\rangle]$
    \EndFunction
\end{stlalgorithm}
The guard checks the input only on $[\theta+a,\theta+b]$, where the operator reads it.
Running Example, Part~6 illustrates Eventually on the readings of Part~2.

\runningexamplefloat[t!]{Part 6: Eventually}{ex:eventually}{
Consider $\Diamond_{[10,30]}(x\ge3)$ for meter $A$; the same query computes, in parallel, the instance of meter $B$: its robustness at $t$ is the largest reading in $[t+10,t+30]$ minus $3$.
The Threshold maps the readings $A{:}0,2$, $A{:}30,4$, $A{:}60,0$, $A{:}90,8$ of Part~2 to $A{:}0,{-1}$, $A{:}30,1$, $A{:}60,{-3}$, $A{:}90,5$.
The output is defined on $[0,60]$, where the window lies in $[0,90]$: it is $1$ on $[0,50)$ (the formula holds), $-3$ on $[50,60)$ (violated), and $5$ at $60$ (holds); it changes at $50$, where no reading occurs, and at $60$, where the reading at $90$ enters the window:

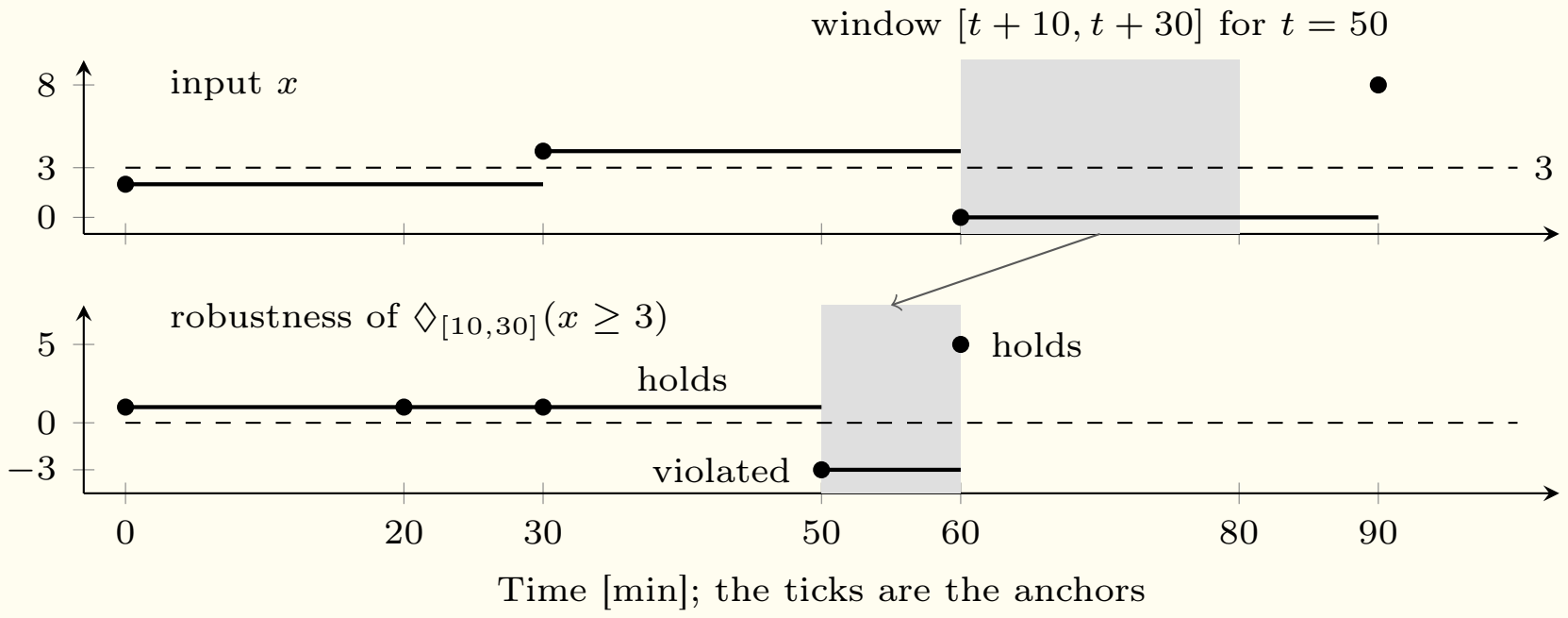
\begin{center}
    \begin{tikzpicture}
        \begin{groupplot}[
            group style={group size=1 by 2, vertical sep=5mm, x descriptions at=edge bottom},
            width=\linewidth, height=2.5cm,
            xmin=-3, xmax=103,
            xtick={0,20,30,50,60,80,90},
            axis lines=left, tick label style={font=\scriptsize}, label style={font=\scriptsize},
            every axis plot/.append style={thick}, clip=false
        ]
            \nextgroupplot[ymin=-1, ymax=9.5, height=2.8cm, ytick={0,3,8}]
            \fill[gray!25] (axis cs:60,-1) rectangle (axis cs:80,9.5);
            \node[font=\scriptsize, anchor=south] at (axis cs:70,9.5) {window $[t+10,t+30]$ for $t=50$};
            \node[font=\scriptsize, anchor=west] at (axis cs:2,8) {input $x$};
            \draw[dashed, thin] (axis cs:0,3) -- (axis cs:100,3) node[font=\scriptsize, anchor=west] {$3$};
            \addplot[jump mark left, no marks] coordinates {(0,2) (30,4) (60,0) (90,0)};
            \addplot[only marks, mark=*, mark size=1.3pt] coordinates {(0,2) (30,4) (60,0) (90,8)};
            \coordinate (win) at (axis cs:70,-1);
            
            \nextgroupplot[ymin=-4.5, ymax=7.5, height=2.9cm, ytick={-3,0,5}, xlabel={Time [\unit{\minute}]; the ticks are the anchors}]
            \fill[gray!25] (axis cs:50,-4.5) rectangle (axis cs:60,7.5);
            \node[font=\scriptsize, anchor=west] at (axis cs:2,6.5) {robustness of $\Diamond_{[10,30]}(x\ge3)$};
            \draw[dashed, thin] (axis cs:0,0) -- (axis cs:100,0);
            \addplot[jump mark left, no marks] coordinates {(0,1) (50,-3) (60,-3)};
            \addplot[only marks, mark=*, mark size=1.3pt] coordinates {(0,1) (20,1) (30,1) (50,-3) (60,5)};
            \node[font=\scriptsize, anchor=south] at (axis cs:40,1) {holds};
            \node[font=\scriptsize, anchor=east] at (axis cs:49,-3) {violated};
            \node[font=\scriptsize, anchor=west] at (axis cs:61,5) {holds};
            \coordinate (pair) at (axis cs:55,7.5);
        \end{groupplot}
        \draw[->, gray!70!black] (win) -- (pair);
    \end{tikzpicture}
\end{center}

The output can change only where a reading enters the window ($t=\tau-30$), becomes its left end, so that the previous reading leaves it ($t=\tau-10$), or is reached by $t$ ($t=\tau$), which gives the anchors $A_A=\{0,20,30,50,60,80,90\}$.
For each anchor $\theta$, $\ctxfn$ emits the largest value in the window $[\theta+10,\theta+30]$, if the input is defined there:
\begin{center}
    \footnotesize
    \begin{tabular}{lccccccc}
        \toprule
        anchor $\theta$ & $0$ & $20$ & $30$ & $50$ & $60$ & $80$ & $90$\\
        window & $[10,30]$ & $[30,50]$ & $[40,60]$ & $[60,80]$ & $[70,90]$ & $[90,110]$ & $[100,120]$\\
        output & $A{:}0,1$ & $A{:}20,1$ & $A{:}30,1$ & $A{:}50,{-3}$ & $A{:}60,5$ & none & none\\
        \bottomrule
    \end{tabular}
\end{center}
For instance, the anchor $50$ has view $C_\varphi^A(50)=\{A{:}30,1,\ A{:}60,{-3},\ A{:}90,5\}$: the latest reading at or before $50$, the reading in $(50,80]$, and the first reading at or after $80$, which only certifies that the input is defined at $80$.
With $\Delta_{\max}=30$, the result at $50$ is final once $\omega_{\mathrm{in}}\ge50+30+30=110$ (\Cref{sec:context}), a sufficient bound: for instance, while $\omega_{\mathrm{in}}\le80$, a reading in $(60,80]$ could still arrive out of order and change it.
}

\subsection{Compilation and correctness}
\label{sec:compilation-correctness}

\paragraph{Compilation.}
For a formula $\varphi$ over the variables $x_1,\dots,x_n$, with $n\ge1$, the query $Q_\varphi$, compiled for $\rho$ (resp.\ $\chi$), has one source per variable $x_i$, providing its input stream $s_i$, and one operator per node $\xi$ of the syntax tree of $\varphi$, with output stream $o_\xi$:
\begin{itemize}
    \item $\xi=\top$: True, with input $s_1$;
    \item $\xi=x_i\bowtie c$: Threshold, with input $s_i$;
    \item $\xi=\neg\xi_1$: Negation, with input $o_{\xi_1}$;
    \item $\xi=\xi_1\wedge\xi_2$ and $\xi=\xi_1\,U_{[a,b]}\,\xi_2$: Conjunction and Until, respectively, with left input $o_{\xi_1}$ and right input $o_{\xi_2}$.
\end{itemize}
The output of the query is $Q_\varphi(\vec s)=o_\varphi$.
True uses only the timestamps of $s_1$, and any input would do; a variable-free formula ($n=0$) needs no query, since its value is constant, $+\infty$ or $-\infty$, on $\mathbb{R}_{\ge0}$.
Identical subformulae may share a node, which does not affect the results below.
The abbreviations may also be kept as nodes of the syntax tree: $\xi=\Diamond_{[a,b]}\xi_1$ is then compiled to Eventually, and $\xi=\Box_{[a,b]}\xi_1$ to Globally, with input $o_{\xi_1}$.

\paragraph{Correctness.}
Let $w=\den{\vec s}=(\den{s_1},\dots,\den{s_n})$ and $\dom w=\bigcap_i\dom\den{s_i}$, which is an interval $[T_0,T_1]$ when nonempty; then the evaluation domain of $\varphi$ (\Cref{sec:preliminaries}) is $\Dom_\varphi(w)=[T_0,\,T_1-\horizon{\varphi}]$, empty if $T_1-T_0<\horizon{\varphi}$.
Through the abbreviations, $\horizon{\Diamond_{[a,b]}\varphi}=\horizon{\Box_{[a,b]}\varphi}=b+\horizon{\varphi}$.

\begin{theorem}[Correctness]
    \label{thm:correctness}
    Let $s_1,\dots,s_n$ satisfy \ref{item:assumption-grid}--\ref{item:assumption-bound} with values in $\mathbb{R}$, let $Q_\varphi$ be compiled for $\rho$ (resp.\ $\chi$), and let $o=Q_\varphi(\vec s)$.
    Then:
    \begin{description}
        \item[Soundness] $\den{o}\restr\rho(\varphi,w)$ (resp.\ $\den{o}\restr\chi(\varphi,w)$).
        \item[Coverage] $\Dom_\varphi(w)\subseteq\dom\den{o}$, \ie, if $\dom w=[T_0,T_1]$ is nonempty, then $[T_0,\,T_1-\horizon{\varphi}]\subseteq\dom\den{o}$.
        \item[Composability] $o$ satisfies \ref{item:assumption-grid}--\ref{item:assumption-bound} for $V_\rho$ (resp.\ $V_\chi$).
    \end{description}
\end{theorem}

Soundness states that the query never emits a wrong verdict, nor a verdict where the semantics is undefined; coverage rules out a query that emits nothing.
Together, they state that $\den{o}$ and $\rho(\varphi,w)$ are both defined and coincide on the whole evaluation domain $\Dom_\varphi(w)$, \ie, that \Cref{fig:correctness} commutes there.
No verdict is lost at the end of the inputs, because Context processes every anchor, the last one included.
Outside $\Dom_\varphi(w)$, $o$ may still carry verdicts where the signals that $\varphi$ reads are defined, \eg, when some input lasts longer than the others; by soundness, they are correct too.
The proof shows more: if $\varphi$ does not contain $\top$ (with Eventually and Globally compiled to their dedicated mappings), then $\den{o}=\rho(\varphi,w)$.
By composability, every Context node of $Q_\varphi$ receives inputs satisfying \ref{item:assumption-grid}--\ref{item:assumption-bound} with the same $\Delta_{\max}$.
Since Context and Stateless never revise outputs (\Cref{sec:context}), verdicts emitted while inputs are still running are final.

\paragraph{Proof outline.}
The proof (Appendix~\ref{sec:correctness}) shows that every mapping is correct in isolation and computes exactly the semantics of its operator on the signals denoted by its inputs (\Cref{lem:pointwise} and \Cref{prop:mappings}).
For an anchor $\theta$, the evaluation function of Conjunction, Until, Eventually, and Globally returns the value of the operator at $\theta$ if it is defined, and nothing otherwise (\Cref{lem:process}); this value does not change until the next anchor, since $t$, $t+a$, and $t+b$ cross no input timestamp in between (\Cref{lem:constancy}).
Since the endpoints of the operator domain are anchors, the output is defined exactly on that domain.
The theorem follows by induction on $\varphi$, as each operator semantics is monotone under restriction (\Cref{lem:locality}).
\section{Evaluation}
\label{sec:evaluation}
We implemented our approach in \tempo~\cite{tempoartifact}, using Flink as \gls{spe}.
Flink instantiates $p$ copies of each operator, and \tempo inherits this parallelism.
\tempo is a direct implementation of the operator mappings of \Cref{sec:mappings}, without the incremental algorithms of dedicated \gls{stl} monitors such as~\cite{donze2013efficient}; the results below thus measure the baseline cost of \gls{stl} on a general-purpose \gls{spe}, leaving monitoring-specific optimizations to future work.

We evaluate \tempo on traces built from real smart-meter data of the company operating the power grid of a Swedish city, addressing three research questions:
\begin{enumerate*}[label=(RQ\arabic*), ref=RQ\arabic*]
    \item\label{item:rq-comparison} how does \tempo perform with respect to \rtamt and \tessla, two reference systems for \gls{stl} monitoring?
    \item\label{item:rq-out-of-order} what is the cost of out-of-order processing?
    \item\label{item:rq-formulae} how do the systems scale with formula count and complexity?
\end{enumerate*}

\paragraph{Use case and data.}
The data comes from hourly electricity consumption readings (\unit{\kilo\watt\hour}) of \num{3000} real smart meters: we use it entirely ($n_\mathrm{meters}=\num{3000}$) and in a reduced version ($n_\mathrm{meters}=\num{300}$).
Each tuple contains a meter identifier, timestamp $\tau$, and consumption $x$; the readings of each meter form one signal.
As indicated by the data owner, consecutive readings of a meter are at most \qty{5}{\hour} apart; we thus set $\Delta_{\max}=\qty{5}{\hour}$ (\ref{item:assumption-bound}).
For each meter, we monitor three formulae:
\begin{align*}
    \varphi_1 &= \Diamond_{[0,\Lambda]}(x>x_{\mathrm{max}}),\\
    \varphi_2 &= \Box_{[0,\Lambda]}\left((x>x_{\mathrm{safe}})\wedge\neg(x>x_{\mathrm{max}})\right),\\
    \varphi_3 &= \top\ U_{[0,\Lambda]}\left((x>x_{\mathrm{warn}})\wedge(x\leq x_{\mathrm{max}})\right),
\end{align*}
with $x_{\mathrm{safe}}=\qty{2.0}{\kilo\watt\hour}$, $x_{\mathrm{warn}}=\qty{3.5}{\kilo\watt\hour}$, $x_{\mathrm{max}}=\qty{5.0}{\kilo\watt\hour}$, and $\Lambda=\qty{3}{\hour}$.
The formulae detect, respectively, a recent spike, sustained elevated-but-in-range consumption, and a recent high-but-in-range reading.
Together they exercise Threshold, Negation, Conjunction, Eventually, Globally, True, and Until.

\paragraph{Systems under comparison.}
\tempo runs on Flink~2.2.1~\cite{flink}: during monitoring, we make it partition the stream by meter.
All operators of a formula use parallelism $p$; the source uses $p=2$ to avoid becoming the bottleneck.

\rtamt~0.4.10~\cite{nickovic2020rtamt} provides a Python-based API for online \gls{stl} monitoring, without key support.
We therefore run one single-threaded process per meter, using its discrete-time interpreter with a one-hour period; every reading feeds the three formulae $\varphi_1, \varphi_2, \varphi_3$.

\tessla~2.1.0~\cite{tessla} is a JVM/Scala-based stream monitor.
We evaluate three variants differing in how parallelism is achieved.
\emph{\tesslaP} runs one process and engine per meter.
\emph{\tesslaM} handles keys in the specification and runs one process per meter partition.
\emph{\tesslaT} assigns the monitors to a pool of worker threads.
By setting the number of partitions or the size of the pool to $p$, we control \tesslaM and \tesslaT parallelism degree.
For \tesslaP, $p=n_\mathrm{meters}$ is fixed; we omit it at \num{3000} meters, as compiling \num{3000} engines in as many processes is prohibitively slow.

In online monitoring, \tessla supports only past temporal modalities, while \rtamt evaluates future formulae by first translating them into past-time ones \cite{yamaguchi2024rtamt}.
To give both baselines the same formulae, we apply this translation, \emph{pastification}~\cite{maler2007synthesizing}, a standard technique for online bounded-future monitoring~\cite{yamaguchi2024rtamt}, operator by operator.
At time~$t$, a translated formula reads exactly the readings in $[t-\Lambda,t]$, which the original formula reads at $t-\Lambda$ (where $\Lambda$ is the right bound of the temporal operator) and thus yields the same verdict, reported at the end of the window instead of at its start. 
As noted in \Cref{sec:preliminaries}, adding past operators would not change the expressive power of our framework.
With past operators and time-ordered input, however, the baselines emit each verdict as soon as the reading at its timestamp arrives, whereas \tempo waits until its watermark guarantees the window is complete, which favors the baselines.
As \rtamt and \tessla do not support out-of-order processing, we exclude them from \ref{item:rq-out-of-order}.

\paragraph{Metrics and procedure.}
We perform two kinds of experiments: with unpaced and with paced input, \ie, when we inject tuples as fast as the system can ingest them or at a given input rate.
During the experiment we measure, once per second, the \emph{throughput}, in tuples per second (\unit{\tuple\per\second}), and total CPU usage across all system processes, in number of cores.
For paced input, we also measure the lag relative to the input schedule and its \emph{drift}, the least-squares lag slope in \unit{\milli\second\per\second}.
A rate is sustainable when throughput matches it and drift stays near zero.
We do not compare verdict latency, which \tessla and \rtamt do not expose; drift instead shows whether latency stays bounded or grows, and how fast, once a system saturates.
We verified that all systems and configurations produce the same monitoring output.

For each configuration, we report average metrics from ten \qty{120}{\second}-long repetitions.
In each repetition, we exclude the first \qty{20}{\second} as warm-up and the last \qty{10}{\second} as cool-down.
We use a KVM virtual machine with \num{92} Intel Xeon Gold 6418H vCPUs, \qty{220}{\giga\byte} RAM, Ubuntu 24.04, Linux~6.8, OpenJDK~26, and Python~3.12.3.

\subsubsection*{\ref{item:rq-comparison}: \tempo against \rtamt and \tessla.}
For \ref{item:rq-comparison}, we use the Boolean semantics; for \tempo, we set $p \in \{1,2,4,8,12,16,32\}$, while for \tesslaT and \tesslaM, we set $p \in \{1,2,4,8,12,16,32,64\}$.
For \tempo and only for $n_\mathrm{meters}=\num{300}$, we also experiment with the quantitative semantics.
\Cref{fig:eval-q1} shows the results of the comparison: \Cref{fig:eval-q1-unpaced} shows the impact of $p$ in the unpaced case; \Cref{fig:eval-q1-paced} shows the main metrics \vs the input rate in the paced case.

\begin{figure}[t]
    \centering
    \begin{subfigure}[T]{0.54\textwidth}
        \centering
        \begin{tikzpicture}[baseline=(current bounding box.north)]
            \begin{groupplot}[
                width=54mm,
                height=43mm,
                group style={
                    group size=1 by 1,
                    horizontal sep=1mm,
                    vertical sep=1mm,
                    xticklabels at=edge bottom,
                    xlabels at=edge bottom,
                    yticklabels at=edge left,
                    ylabels at=edge left
                },
                scale only axis,            
                gridded,
                xlabel={CPU [cores]},
                ylabel={Throughput [\unit{\mega\tuple\per\second}]},
                scaled y ticks=base 10:-6,
                ytick scale label code/.code={}
            ]
                \nextgroupplot[title={Unpaced input}]
                \linem[lcolor=PM1-A]{plots/q1__tempo_300m.csv}{col sep=comma}{x}{y}
                \linem[lcolor=PM1-A,ltype=densely dashed,mtype=square*]{plots/q1__tempo_3000m.csv}{col sep=comma}{x}{y}
                \linem[lcolor=PM1-A,ltype=densely dotted,mtype=triangle*]{plots/q2-robustness__flink-robustness_300m.csv}{col sep=comma}{x}{y}
                \linem[lcolor=PM1-B]{plots/q1__tessla-processes_300m.csv}{col sep=comma}{x}{y}
                \linem[lcolor=PM1-C]{plots/q1__tessla-threads_300m.csv}{col sep=comma}{x}{y}
                \linem[lcolor=PM1-C,ltype=densely dashed,mtype=square*]{plots/q1__tessla-threads_3000m.csv}{col sep=comma}{x}{y}
                \linem[lcolor=PM1-D]{plots/q1__tessla-multikeys_300m.csv}{col sep=comma}{x}{y}
                \linem[lcolor=PM1-D,ltype=densely dashed,mtype=square*]{plots/q1__tessla-multikeys_3000m.csv}{col sep=comma}{x}{y}
                \linem[lcolor=PM1-F]{plots/q1__rtamt-processes_300m.csv}{col sep=comma}{x}{y}
                \linem[lcolor=PM1-F,ltype=densely dashed,mtype=square*]{plots/q1__rtamt-processes_3000m.csv}{col sep=comma}{x}{y}
                \node [coordinate,pin=left:{\color{PM1-A}\legendtext{$p=12$}}] at (axis cs:38.91,2205378) {};
                \node [coordinate,pin=above:{\color{PM1-C}\legendtext{$p=64$}}] at (axis cs:53.62,584375) {};
                \node [coordinate,pin=30:{\color{PM1-D}\legendtext{$p=32$}}] at (axis cs:32.89,130631) {};
            \end{groupplot}
        \end{tikzpicture}
        \\
        \addlegendimageintext{line legend image={lcolor=PM1-A}}\legendtext{\tempo}
        \addlegendimageintext{line legend image={lcolor=PM1-B}}\legendtext{\tesslaP}
        \addlegendimageintext{line legend image={lcolor=PM1-C}}\legendtext{\tesslaT}
        \addlegendimageintext{line legend image={lcolor=PM1-D}}\legendtext{\tesslaM}
        \addlegendimageintext{line legend image={lcolor=PM1-F}}\legendtext{\rtamt}
        \\
        \addlegendimageintext{linem legend image={lcolor=black}}\legendtext{Bool., $n_\mathrm{meters}=300$}
        \addlegendimageintext{linem legend image={lcolor=black,ltype=densely dashed,mtype=square*}}\legendtext{Bool., $\num{3000}$}
        \addlegendimageintext{linem legend image={lcolor=black,ltype=densely dotted,mtype=triangle*}}\legendtext{Quant., $\num{300}$}
        \caption{
            Throughput \vs CPU at different values of $p$ with unpaced input.
            The $p$ value giving the largest throughput is highlighted.
            \label{fig:eval-q1-unpaced}
        }
    \end{subfigure}
    \hfill
    \begin{subfigure}[T]{0.43\textwidth}
        \centering
        \begin{tikzpicture}[baseline=(current bounding box.north)]
            \begin{groupplot}[
                width=42mm,
                height=13mm,
                group style={
                    group size=1 by 3,
                    horizontal sep=1mm,
                    vertical sep=2mm,
                    xticklabels at=edge bottom,
                    xlabels at=edge bottom,
                    yticklabels at=edge left,
                    ylabels at=edge left
                },
                scale only axis,            
                gridded,
                xlabel={Input rate [\unit{\mega\tuple\per\second}]},
                scaled x ticks=base 10:-6,
                ytick scale label code/.code={},
                xtick scale label code/.code={}
            ]
                \nextgroupplot[ylabel={Thr. [\unit{\mega\tuple\per\second}]}, scaled y ticks=base 10:-6, title={Paced input}]
                \linep[lcolor=PM1-A]{plots/q1_rate_sweep_meters300__throughput_mean__tempo.csv}{col sep=comma}{x}{y}
                \linep[lcolor=PM1-C]{plots/q1_rate_sweep_meters300__throughput_mean__tessla-threads.csv}{col sep=comma}{x}{y}
                \linep[lcolor=PM1-F]{plots/q1_rate_sweep_meters300__throughput_mean__rtamt.csv}{col sep=comma}{x}{y}
                \nextgroupplot[ylabel={CPU [cores]}]
                \linep[lcolor=PM1-A]{plots/q1_rate_sweep_meters300__cpu_mean__tempo.csv}{col sep=comma}{x}{y}
                \linep[lcolor=PM1-C]{plots/q1_rate_sweep_meters300__cpu_mean__tessla-threads.csv}{col sep=comma}{x}{y}
                \linep[lcolor=PM1-F]{plots/q1_rate_sweep_meters300__cpu_mean__rtamt.csv}{col sep=comma}{x}{y}
                \nextgroupplot[ylabel={Drift [\unit{\milli\second\per\second}]}]
                \linep[lcolor=PM1-A]{plots/q1_rate_sweep_meters300__lag_slope_median__tempo.csv}{col sep=comma}{x}{y}
                \linep[lcolor=PM1-C]{plots/q1_rate_sweep_meters300__lag_slope_median__tessla-threads.csv}{col sep=comma}{x}{y}
                \linep[lcolor=PM1-F]{plots/q1_rate_sweep_meters300__lag_slope_median__rtamt.csv}{col sep=comma}{x}{y}
            \end{groupplot}
        \end{tikzpicture}
        \\
        \addlegendimageintext{line legend image={lcolor=PM1-A}}\legendtext{\tempo $p=16$}
        \addlegendimageintext{line legend image={lcolor=PM1-C}}\legendtext{\tesslaT $p=32$}\\
        \addlegendimageintext{line legend image={lcolor=PM1-F}}\legendtext{\rtamt}        
        \caption{
            Throughput, CPU, and drift \vs paced input rate with Boolean semantics and $n_\mathrm{meters}=300$.
            \label{fig:eval-q1-paced}
        }
    \end{subfigure}
    \caption{
        Comparison of \tempo, \tessla, and \rtamt.
    }
    \label{fig:eval-q1}
\end{figure}

\paragraph{Unpaced input.}
\Cref{fig:eval-q1-unpaced} makes apparent that \tempo (\addlegendimageintext{linem legend image={lcolor=PM1-A}}) achieves the highest throughput (with $p=12$): the gap is large ($\approx +\qty{1.5}{\mega\tuple\per\second}$) with respect to \tessla variants (\addlegendimageintext{linem legend image={lcolor=PM1-B}}\addlegendimageintext{linem legend image={lcolor=PM1-C}}\addlegendimageintext{linem legend image={lcolor=PM1-D}}), smaller with respect to \rtamt (\addlegendimageintext{linem legend image={lcolor=PM1-F}}, $\approx +\qty{0.8}{\mega\tuple\per\second}$).
Moreover, \tempo uses fewer cores than \rtamt ($\approx \num{40}$ \vs $\approx \num{90}$) despite exhibiting a greater throughput.
These observations hold for both \num{300} and \num{3000} meters: moving from one to the other changes throughput proportionally less for \tempo than for \tesslaT, and does not affect \tesslaM.
Similarly, \tempo performance stays the same when using the quantitative semantics (\addlegendimageintext{linem legend image={lcolor=PM1-A,ltype=densely dotted,mtype=triangle*}} \vs \addlegendimageintext{linem legend image={lcolor=PM1-A}}).

The impact of $p$ on throughput and CPU usage is as expected: increasing the degree of parallelism is beneficial for throughput.
However, throughput peaks at $p=\num{12}$ for \tempo (\addlegendimageintext{linem legend image={lcolor=PM1-A}}) and plateaus beyond $p=\num{32}$ for \tesslaT (\addlegendimageintext{linem legend image={lcolor=PM1-C}}) and \tesslaM (\addlegendimageintext{linem legend image={lcolor=PM1-D}}).
The CPU usage always increases with $p$.
Systems for which the parallelism is not settable, \tesslaP (\addlegendimageintext{linem legend image={lcolor=PM1-B}}) and \rtamt (\addlegendimageintext{linem legend image={lcolor=PM1-F}}), always saturate the CPU.

\paragraph{Paced input.}
\Cref{fig:eval-q1-paced} highlights the differences among systems in terms of sustainable throughput.
Here we report only the results for \num{300} meters and one representative configuration of each system: \tempo with $p=16$, \tesslaT with $p=32$, and \rtamt.
\tempo (\addlegendimageintext{line legend image={lcolor=PM1-A}}) outperforms both competitors: it sustains $\approx \qty{2}{\mega\tuple\per\second}$; \rtamt (\addlegendimageintext{line legend image={lcolor=PM1-F}}) saturates at $\approx \qty{1.3}{\mega\tuple\per\second}$, \tesslaT (\addlegendimageintext{line legend image={lcolor=PM1-C}}) at $\approx \qty{600}{\kilo\tuple\per\second}$.
These figures are visible in the throughput and drift plots.
Consistently with the unpaced case, \tempo consumes fewer cores than \tesslaT and \rtamt for the same input rate: the gap is much larger with respect to the latter.

\subsubsection*{\ref{item:rq-out-of-order}: cost of out-of-order tuples.}
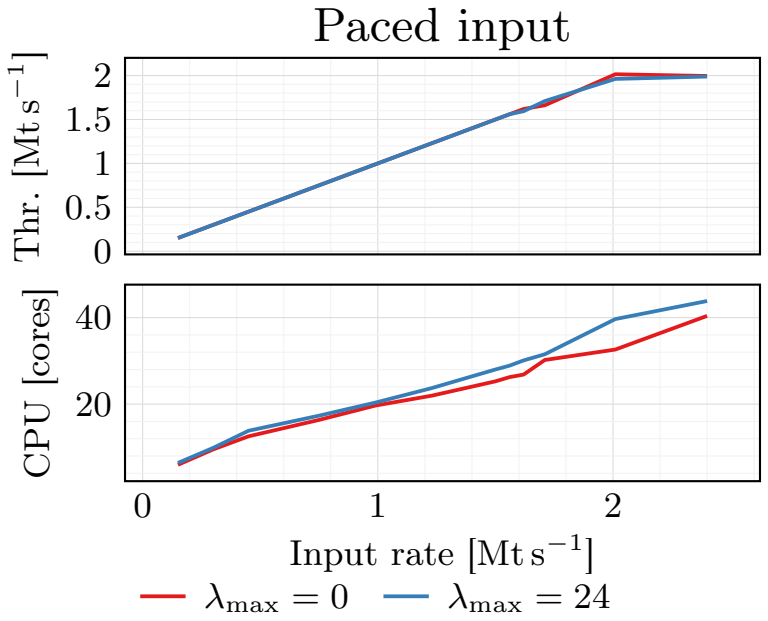
\begin{figure}[t]
    \centering
    \begin{subfigure}[T]{0.54\textwidth}
        \centering
        \begin{tikzpicture}[baseline=(current bounding box.north)]
            \begin{groupplot}[
                width=54mm,
                height=28mm,
                group style={
                    group size=1 by 1,
                    horizontal sep=1mm,
                    vertical sep=1mm,
                    xticklabels at=edge bottom,
                    xlabels at=edge bottom,
                    yticklabels at=edge left,
                    ylabels at=edge left
                },
                scale only axis,            
                gridded,
                xlabel={CPU [cores]},
                ylabel={Throughput [\unit{\mega\tuple\per\second}]},
                scaled y ticks=base 10:-6,
                ytick scale label code/.code={}
            ]
                \nextgroupplot[title={Unpaced input}]
                \linem[lcolor=PM1-A]{plots/q1__tempo_300m.csv}{col sep=comma}{x}{y}
                \linem[lcolor=PM1-D]{plots/q2__k3_300m.csv}{col sep=comma}{x}{y}
                \linem[lcolor=PM1-C]{plots/q2__k12_300m.csv}{col sep=comma}{x}{y}
                \linem[lcolor=PM1-B]{plots/q2__k24_300m.csv}{col sep=comma}{x}{y}
            \end{groupplot}
        \end{tikzpicture}
        \\
        \addlegendimageintext{line legend image={lcolor=PM1-A}}\legendtext{$\lambda_{\max}=0$}
        \addlegendimageintext{line legend image={lcolor=PM1-D}}\legendtext{$\lambda_{\max}=3$}
        \addlegendimageintext{line legend image={lcolor=PM1-C}}\legendtext{$\lambda_{\max}=12$}
        \addlegendimageintext{line legend image={lcolor=PM1-B}}\legendtext{$\lambda_{\max}=24$}
        \caption{
            Throughput \vs CPU at different values of $p$ with unpaced input.
            \label{fig:eval-q2-unpaced}
        }
    \end{subfigure}
    \hfill
    \begin{subfigure}[T]{0.43\textwidth}
        \centering
        \begin{tikzpicture}[baseline=(current bounding box.north)]
            \begin{groupplot}[
                width=42mm,
                height=13mm,
                group style={
                    group size=1 by 2,
                    horizontal sep=1mm,
                    vertical sep=2mm,
                    xticklabels at=edge bottom,
                    xlabels at=edge bottom,
                    yticklabels at=edge left,
                    ylabels at=edge left
                },
                scale only axis,            
                gridded,
                xlabel={Input rate [\unit{\mega\tuple\per\second}]},
                scaled x ticks=base 10:-6,
                ytick scale label code/.code={},
                xtick scale label code/.code={}
            ]
                \nextgroupplot[ylabel={Thr. [\unit{\mega\tuple\per\second}]}, scaled y ticks=base 10:-6, title={Paced input}]
                \linep[lcolor=PM1-A]{plots/q2_rate_sweep_meters300__throughput_mean__tempo.csv}{col sep=comma}{x}{y}
                \linep[lcolor=PM1-B]{plots/q2_rate_sweep_meters300__throughput_mean__k24.csv}{col sep=comma}{x}{y}
                \nextgroupplot[ylabel={CPU [cores]}]
                \linep[lcolor=PM1-A]{plots/q2_rate_sweep_meters300__cpu_mean__tempo.csv}{col sep=comma}{x}{y}
                \linep[lcolor=PM1-B]{plots/q2_rate_sweep_meters300__cpu_mean__k24.csv}{col sep=comma}{x}{y}
            \end{groupplot}
        \end{tikzpicture}
        \\
        \addlegendimageintext{line legend image={lcolor=PM1-A}}\legendtext{$\lambda_{\max}=0$}
        \addlegendimageintext{line legend image={lcolor=PM1-B}}\legendtext{$\lambda_{\max}=24$}
        \caption{
            Throughput and CPU \vs paced input rate with $p=16$.
            \label{fig:eval-q2-paced}
        }
    \end{subfigure}
    \caption{
        Impact of tuple disorder $\lambda_{\max}$ on \tempo performance with $n_\mathrm{meters}=\num{300}$ and the Boolean semantics.
    }
    \label{fig:eval-q2}
\end{figure}

We introduce disorder by delaying each tuple by $\lambda\sim U(\{0,\dots,\lambda_{\max}\})$ samples, with $\lambda_{\max} \in\{0,3,12,24\}$ ($\lambda_{\max}=0$ is in order).
We experiment with $n_\mathrm{meters}=\num{300}$ and the Boolean semantics.
As \Cref{fig:eval-q2} shows (in the same format as \Cref{fig:eval-q1}, but without the drift), for both the unpaced and paced input, \tempo is robust to disorder in the input tuples.

In the unpaced case, the gap between the throughput achieved with (\addlegendimageintext{linem legend image={lcolor=PM1-D}}\addlegendimageintext{linem legend image={lcolor=PM1-C}}\addlegendimageintext{linem legend image={lcolor=PM1-B}}) or without (\addlegendimageintext{linem legend image={lcolor=PM1-A}}) disorder is negligible ($\approx -\qty{100}{\kilo\tuple\per\second}$ at $\approx \qty{2.2}{\mega\tuple\per\second}$, \ie, lower than \qty{5}{\percent}).
That is, the way $p$ affects the throughput--CPU trade-off is not affected by disorder.
Interestingly, increasing the degree of disorder has no further impact, suggesting that \tempo might remain robust even to larger values of $\lambda_{\max}$.

In the paced case, the throughput sustainability is robust to disorder: no systematic difference is visible in the throughput plot, between $\lambda_{\max}=0$ (\addlegendimageintext{line legend image={lcolor=PM1-A}}) and $\lambda_{\max}=24$ (\addlegendimageintext{line legend image={lcolor=PM1-B}}).
The impact on CPU is visible: out-of-order tuples increase the number of used cores, up to \qty{25}{\percent} at \qty{2}{\mega\tuple\per\second} input rate.

\subsubsection*{\ref{item:rq-formulae}: scaling with formula count and complexity.}
We generate the formulae to monitor parametrically, using the temporal nesting depth $d$ as a proxy for complexity.
Formula $i$ is $\varphi_i^{(d)}$, built recursively from $\varphi_i^{(0)} = x > c_{i,0}$ as
$\varphi_i^{(j)}=\Diamond_{[0,3]}\varphi_i^{(j-1)} \land \neg\Diamond_{[0,W_j]}(x>c_{i,j})$ for odd $j$ and
$\varphi_i^{(j)}=\Box_{[0,2]}\varphi_i^{(j-1)} \land \Diamond_{[0,W_j]}(x>c_{i,j})$ for even $j$,
where $W_j$ is \qtylist{3;5;8}{\hour} for $j=1$, $2$, $3$, so both conjuncts read the same interval.
The second conjunct alternates the absence of a reading above a high threshold and the presence of one above a low threshold, so the conjunction is never trivially true or false.
Given $n$ and $d$, we build $n$ formulae $\varphi_1,\dots,\varphi_n$ with this same structure but distinct thresholds $c_{i,j}$, so that no subformula is shared within or across formulae.

We use $n_\mathrm{meters}=\num{92}$ (one per vCPU), Boolean semantics, unpaced input, $d \in \{1,2,3\}$, and $n \in \{1,2,4,6,8,10\}$.
\rtamt and \tesslaP run one process per meter; to exploit the machine as they do, rather than a single query with tens of formulae, \tempo runs eight independent Flink queries ($p=1$).

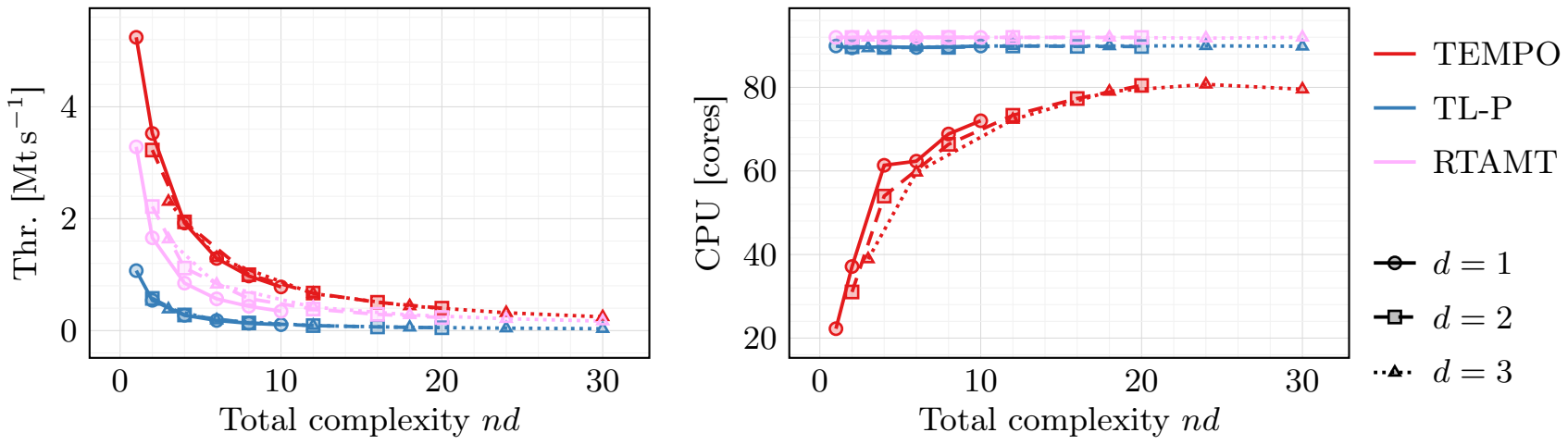
\begin{figure}
    \centering
    \begin{tikzpicture}[baseline=(current bounding box.center)]
        \begin{groupplot}[
            width=40mm,
            height=25mm,
            group style={
                group size=2 by 1,
                horizontal sep=10mm,
                vertical sep=2mm,
                xticklabels at=edge bottom,
                xlabels at=edge bottom
            },
            scale only axis,            
            gridded,
            xlabel={Total complexity $nd$},
            ytick scale label code/.code={},
        ]
            \nextgroupplot[ylabel={Thr. [\unit{\mega\tuple\per\second}]}, scaled y ticks=base 10:-6]
            \linem[lcolor=PM1-A]{plots/size_throughput__tempo_d1.csv}{col sep=comma}{x}{y}
            \linem[lcolor=PM1-A,ltype=densely dashed,mtype=square*]{plots/size_throughput__tempo_d2.csv}{col sep=comma}{x}{y}
            \linem[lcolor=PM1-A,ltype=densely dotted,mtype=triangle*]{plots/size_throughput__tempo_d3.csv}{col sep=comma}{x}{y}
            \linem[lcolor=PM1-B]{plots/size_throughput__tessla-processes_d1.csv}{col sep=comma}{x}{y}
            \linem[lcolor=PM1-B,ltype=densely dashed,mtype=square*]{plots/size_throughput__tessla-processes_d2.csv}{col sep=comma}{x}{y}
            \linem[lcolor=PM1-B,ltype=densely dotted,mtype=triangle*]{plots/size_throughput__tessla-processes_d3.csv}{col sep=comma}{x}{y}
            \linem[lcolor=PM1-F]{plots/size_throughput__rtamt-processes_d1.csv}{col sep=comma}{x}{y}
            \linem[lcolor=PM1-F,ltype=densely dashed,mtype=square*]{plots/size_throughput__rtamt-processes_d2.csv}{col sep=comma}{x}{y}
            \linem[lcolor=PM1-F,ltype=densely dotted,mtype=triangle*]{plots/size_throughput__rtamt-processes_d3.csv}{col sep=comma}{x}{y}
            \nextgroupplot[ylabel={CPU [cores]}]
            \linem[lcolor=PM1-A]{plots/size_cpu__tempo_d1.csv}{col sep=comma}{x}{y}
            \linem[lcolor=PM1-A,ltype=densely dashed,mtype=square*]{plots/size_cpu__tempo_d2.csv}{col sep=comma}{x}{y}
            \linem[lcolor=PM1-A,ltype=densely dotted,mtype=triangle*]{plots/size_cpu__tempo_d3.csv}{col sep=comma}{x}{y}
            \linem[lcolor=PM1-B]{plots/size_cpu__tessla-processes_d1.csv}{col sep=comma}{x}{y}
            \linem[lcolor=PM1-B,ltype=densely dashed,mtype=square*]{plots/size_cpu__tessla-processes_d2.csv}{col sep=comma}{x}{y}
            \linem[lcolor=PM1-B,ltype=densely dotted,mtype=triangle*]{plots/size_cpu__tessla-processes_d3.csv}{col sep=comma}{x}{y}
            \linem[lcolor=PM1-F]{plots/size_cpu__rtamt-processes_d1.csv}{col sep=comma}{x}{y}
            \linem[lcolor=PM1-F,ltype=densely dashed,mtype=square*]{plots/size_cpu__rtamt-processes_d2.csv}{col sep=comma}{x}{y}
            \linem[lcolor=PM1-F,ltype=densely dotted,mtype=triangle*]{plots/size_cpu__rtamt-processes_d3.csv}{col sep=comma}{x}{y}
        \end{groupplot}
    \end{tikzpicture}
    \begin{minipage}{2cm}
        \begin{tabular}{l}
            \addlegendimageintext{line legend image={lcolor=PM1-A}}\legendtext{\tempo}\\
            \addlegendimageintext{line legend image={lcolor=PM1-B}}\legendtext{\tesslaP}\\
            \addlegendimageintext{line legend image={lcolor=PM1-F}}\legendtext{\rtamt}
        \end{tabular}
        \\[3mm]
        \begin{tabular}{l}
            \addlegendimageintext{linem legend image={lcolor=black}}\legendtext{$d=1$}\\
            \addlegendimageintext{linem legend image={lcolor=black,ltype=densely dashed,mtype=square*}}\legendtext{$d=2$}\\
            \addlegendimageintext{linem legend image={lcolor=black,ltype=densely dotted,mtype=triangle*}}\legendtext{$d=3$}
        \end{tabular}
    \end{minipage}
    \caption{
        Impact of formula count and complexity with $n_\mathrm{meters}=\num{92}$, the Boolean semantics, and the unpaced input.
    }
    \label{fig:eval-q3}
\end{figure}

\Cref{fig:eval-q3} confirms, in general, that \tempo (\addlegendimageintext{line legend image={lcolor=PM1-A}}) outperforms both \tesslaP (\addlegendimageintext{line legend image={lcolor=PM1-B}}) and \rtamt (\addlegendimageintext{line legend image={lcolor=PM1-F}}): for every total formulae complexity $nd$, \tempo achieves the largest throughput while consuming the least CPU.
The gain in CPU usage is the largest for low total complexity, as both baselines always saturate the CPU.

The impact of formulae count and complexity is in general the same for all the three systems: the greater the total complexity, the smaller the throughput.
However, the decrease in throughput (with respect to the maximum obtained at $nd=1$) is proportionally the largest for \tesslaP, while \tempo and \rtamt decrease comparably: \tempo slightly less for $d \le 2$, slightly more for $d=3$. Across all these configurations, \tempo achieves $1.41$--$2.28\times$ the throughput of \rtamt and $4.89$--$7.90\times$ that of \tesslaP, while consuming fewer CPU resources.
These results are particularly encouraging given that \tempo recomputes each verdict by scanning the corresponding view, without exploiting incremental monitoring algorithms.
They suggest that \gls{spe}-based execution can already provide substantial performance benefits, leaving further opportunities for monitoring-specific optimizations.

\section{Related Work}
\label{sec:related-work}

\paragraph{\Acrshort{stl} monitoring.}
\Gls{stl}~\cite{maler2004monitoring} supports both Boolean and quantitative robustness semantics~\cite{donze2010robust}, with efficient algorithms for robustness monitoring~\cite{donze2013efficient}.
Breach~\cite{donze2010breach} and S-TaLiRo~\cite{annpureddy2011s} focus on simulation-based testing and falsification, whereas \rtamt~\cite{nickovic2020rtamt} provides both offline and online \gls{stl} monitoring for discrete- and dense-time signals.
\citet{deshmukh2017robust} introduce interval robustness semantics to evaluate satisfaction before the formula horizon, an aspect not currently addressed by \tempo.
\citet{bellanger2025formally} and \citet{kenwright2026synchronous} propose formally correct compilations of synchronous \gls{stl} into Lustre observers with three-valued semantics, but neither supports quantitative semantics or handles out-of-order inputs.

\paragraph{Stream runtime verification.}
\tessla composes timestamped-stream transformations~\cite{convent2018tessla}; its proved concurrent evaluator tolerates differing source rates but requires timestamp-ordered sources~\cite{leucker2020nonsynchronized}.
RTLola supports variable-rate inputs, real-time sliding windows, and static resource analysis~\cite{faymonville2019streamlab}.
Both use dedicated specification languages and monitoring runtimes, rather than compiling \gls{stl} into standard operators of a general-purpose \gls{spe}.

\paragraph{Temporal monitoring on stream platforms.}
\citet{schneider2021scalable} use Flink to distribute event streams among independent MonPoly or DejaVu instances.
\citet{basin2020scalable} address distributed, out-of-order \gls{mfotl} monitoring through slicing and watermark-based reordering, proving soundness and completeness of the distributed monitoring framework. 

TimelyMon~\cite{reese2025timelymon} compiles \gls{mfotl} into custom Timely Dataflow operators, supporting parallelism, out-of-order inputs, and early verdicts.
Unlike \tempo, its compilation targets a specific execution framework and is not accompanied by a semantic-preservation proof.
Moreover, TimelyMon evaluates relational events at discrete time-points, whereas \tempo monitors piecewise-constant signals with both Boolean and quantitative robustness semantics.
A meaningful performance comparison would therefore require a semantics-preserving encoding of signals and \gls{stl} specifications into TimelyMon's relational model, which is beyond our scope.

\citet{bortolussi2019automatic} compile a past-time \gls{strel} fragment into Flink queries with three-valued Boolean verdicts and sorted input, without future-time operators or robustness.
Differently from \tempo, they give no semantic-preservation proof beyond suggesting structural induction, and use neither real data nor monitor baselines.

\section{Conclusions and future work}
\label{sec:conclusions}
We introduced \tempo, a framework for compiling bounded future-time \gls{stl} into standard \gls{spe} operators, with formal correctness guarantees.
At its core, Context separates temporal semantics from stream execution and is implemented using Stateless and Aggregate.
We proved that the compilation preserves Boolean satisfaction and quantitative robustness, ensures output coverage, and supports compositional monitoring (\Cref{thm:correctness}).
This approach enables parallel execution on \glspl{spe} and connects temporal monitoring with complex-event recognition~\cite{gulisano2024aggregates}.

We implemented \tempo on Apache Flink, supporting piecewise-constant signals and out-of-order inputs.
On smart-meter workloads, \tempo achieves higher peak throughput than \tessla and \rtamt while using fewer CPU resources, and sustains about \qty{1.5}{\mega\tuple\per\second} under disorder.
To our knowledge, no previous approach combines these semantic guarantees with compilation into standard \gls{spe} operators and out-of-order processing.

Beyond the considered \gls{stl} fragment, Context provides a foundation for extending the framework to other temporal operators and semantics.
By \Cref{thm:context-implementation}, any guarded evaluation function compatible with Context can be implemented using Stateless and Aggregate.
Thus, extending the supported temporal vocabulary or introducing alternative semantics, such as interval-based monitoring, requires defining suitable evaluation functions and proving their correctness.
Our current implementation deliberately favors simple evaluation functions, prioritizing correctness and comparison with established monitoring tools.

Future work includes extending \tempo to piecewise-linear signals and temporal operators involving cumulative time, as in CT-\gls{stl}~\cite{chen2025ctstl}, or integrals and filtering~\cite{silvetti2025integral}.
We also plan to optimize Aggregate execution through single-window and pane-based hybrid plans, and investigate provenance-enriched outputs, heterogeneous edge-to-cloud deployments, and GPU/FPGA implementations.

\bibliographystyle{splncs04nat}
\bibliography{references}

@inproceedings{gulisano2024aggregates,
  author    = {Vincenzo Gulisano and Alessandro Margara},
  title     = {Aggregates Are All You Need (to Bridge Stream Processing and Complex Event Recognition)},
  booktitle = {Proceedings of the 18th ACM International Conference on Distributed and Event-Based Systems (DEBS)},
  pages     = {66--77},
  publisher = {ACM},
  year      = {2024}
}

@misc{tempoartifact,
  key          = {TEMPO},
  title        = {Artifact Repository},
  howpublished = {\url{https://anonymous.4open.science/r/tempo-artifact/}},
  year         = {2026}
}

@misc{flink,
  author       = {{Apache Software Foundation}},
  title        = {Apache {Flink}},
  howpublished = {\url{https://flink.apache.org}},
  year         = {2026},
  note         = {Accessed: 2026-08-20}
}

@inproceedings{bortolussi2019automatic,
  title     = {Automatic Translation of Spatio-Temporal Logics to Streaming-Based Monitoring Applications for {IoT}-Equipped Autonomous Agents},
  author    = {Bortolussi, Luca and Gulisano, Vincenzo and Medvet, Eric and Palyvos-Giannas, Dimitrios},
  booktitle = {Proceedings of the 6th International Workshop on Middleware and Applications for the Internet of Things (M4IoT)},
  pages     = {7--12},
  publisher = {ACM},
  year      = {2019},
  doi       = {10.1145/3366610.3368097}
}

@article{palyvos2020ananke,
  title     = {Ananke: A Streaming Framework for Live Forward Provenance},
  author    = {Palyvos-Giannas, Dimitris and Havers, Bastian and Papatriantafilou, Marina and Gulisano, Vincenzo},
  journal   = {Proceedings of the VLDB Endowment},
  volume    = {14},
  number    = {3},
  pages     = {391--403},
  year      = {2020},
  publisher = {VLDB Endowment},
  doi       = {10.14778/3430915.3430928}
}

@inproceedings{gulisano2020role,
  title     = {The Role of Event-Time Order in Data Streaming Analysis},
  author    = {Gulisano, Vincenzo and Palyvos-Giannas, Dimitris and Havers, Bastian and Papatriantafilou, Marina},
  booktitle = {Proceedings of the 14th ACM International Conference on Distributed and Event-Based Systems (DEBS)},
  pages     = {214--217},
  publisher = {ACM},
  year      = {2020}
}

@article{carbone2015flink,
  author  = {Paris Carbone and Asterios Katsifodimos and Stephan Ewen and Volker Markl and Seif Haridi and Kostas Tzoumas},
  title   = {Apache {Flink}: Stream and Batch Processing in a Single Engine},
  journal = {Bulletin of the IEEE Computer Society Technical Committee on Data Engineering},
  volume  = {38},
  number  = {4},
  pages   = {28--38},
  year    = {2015}
}

@inproceedings{maler2004monitoring,
  author    = {Oded Maler and Dejan Ni{\v{c}}kovi{\'c}},
  title     = {Monitoring Temporal Properties of Continuous Signals},
  booktitle = {Formal Techniques, Modelling and Analysis of Timed and Fault-Tolerant Systems (FORMATS/FTRTFT 2004)},
  series    = {LNCS},
  volume    = {3253},
  pages     = {152--166},
  publisher = {Springer},
  year      = {2004},
  doi       = {10.1007/978-3-540-30206-3_12}
}

@inproceedings{donze2010robust,
  author    = {Alexandre Donz{\'e} and Oded Maler},
  title     = {Robust Satisfaction of Temporal Logic over Real-Valued Signals},
  booktitle = {Formal Modeling and Analysis of Timed Systems (FORMATS 2010)},
  series    = {LNCS},
  volume    = {6246},
  pages     = {92--106},
  publisher = {Springer},
  year      = {2010},
  doi       = {10.1007/978-3-642-15297-9_9}
}

@inproceedings{donze2013efficient,
  author    = {Alexandre Donz{\'e} and Thomas Ferr{\`e}re and Oded Maler},
  title     = {Efficient Robust Monitoring for {STL}},
  booktitle = {Computer Aided Verification (CAV 2013)},
  series    = {LNCS},
  volume    = {8044},
  pages     = {264--279},
  publisher = {Springer},
  year      = {2013},
  doi       = {10.1007/978-3-642-39799-8_19}
}

@article{deshmukh2017robust,
  author  = {Jyotirmoy V. Deshmukh and Alexandre Donz{\'e} and Shromona Ghosh and Xiaoqing Jin and Garvit Juniwal and Sanjit A. Seshia},
  title   = {Robust Online Monitoring of Signal Temporal Logic},
  journal = {Formal Methods in System Design},
  volume  = {51},
  number  = {1},
  pages   = {5--30},
  year    = {2017},
  doi     = {10.1007/s10703-017-0286-7}
}

@incollection{bartocci2018survey,
  author    = {Ezio Bartocci and Jyotirmoy V. Deshmukh and Alexandre Donz{\'e} and Georgios Fainekos and Oded Maler and Dejan Ni{\v{c}}kovi{\'c} and Sriram Sankaranarayanan},
  title     = {Specification-Based Monitoring of Cyber-Physical Systems: A Survey on Theory, Tools and Applications},
  booktitle = {Lectures on Runtime Verification: Introductory and Advanced Topics},
  editor    = {Ezio Bartocci and Yli{\`e}s Falcone},
  series    = {LNCS},
  volume    = {10457},
  pages     = {135--175},
  publisher = {Springer},
  year      = {2018},
  doi       = {10.1007/978-3-319-75632-5_5}
}

@inproceedings{nickovic2020rtamt,
  author    = {Dejan Ni{\v{c}}kovi{\'c} and Tomoya Yamaguchi},
  title     = {{RTAMT}: Online Robustness Monitors from {STL}},
  booktitle = {Automated Technology for Verification and Analysis (ATVA 2020)},
  series    = {LNCS},
  volume    = {12302},
  pages     = {564--571},
  publisher = {Springer},
  year      = {2020}
}

@article{bellanger2025formally,
  author  = {C{\'e}line Bellanger and Pierre-Lo{\"i}c Garoche and Matthieu Martel and C{\'e}lia Picard},
  title   = {Formally Proved Specification of Non-Nested {STL} Formulas as Synchronous Observers},
  journal = {Science of Computer Programming},
  volume  = {245},
  pages   = {103315},
  year    = {2025}
}

@misc{kenwright2026synchronous,
  author       = {Logan Kenwright and Partha Roop and Sobhan Chatterjee and Nathan Allen},
  title        = {Synchronous Observers Revisited for Runtime Verification of {Lustre} Using {STL}},
  howpublished = {arXiv:2608.12693. To appear in Runtime Verification (RV 2026)},
  year         = {2026}
}

@misc{tessla,
  author       = {{TeSSLa Project}},
  title        = {{TeSSLa}: Temporal Stream-based Specification Language},
  howpublished = {\url{https://www.tessla.io/}},
  year         = {2026},
  note         = {Accessed: 2026-09-01}
}

@inproceedings{convent2018tessla,
  author    = {Lukas Convent and Sebastian Hungerecker and Martin Leucker and Torben Scheffel and Malte Schmitz and Daniel Thoma},
  title     = {{TeSSLa}: Temporal Stream-Based Specification Language},
  booktitle = {Formal Methods: Foundations and Applications (SBMF 2018)},
  series    = {LNCS},
  volume    = {11254},
  pages     = {144--162},
  publisher = {Springer},
  year      = {2018},
  doi       = {10.1007/978-3-030-03044-5_10}
}

@article{leucker2020nonsynchronized,
  author  = {Martin Leucker and C{\'e}sar S{\'a}nchez and Torben Scheffel and Malte Schmitz and Alexander Schramm},
  title   = {Runtime Verification of Real-Time Event Streams under Non-Synchronized Arrival},
  journal = {Software Quality Journal},
  volume  = {28},
  number  = {2},
  pages   = {745--787},
  year    = {2020}
}

@inproceedings{faymonville2019streamlab,
  author    = {Peter Faymonville and Bernd Finkbeiner and Malte Schledjewski and Maximilian Schwenger and Marvin Stenger and Leander Tentrup and Hazem Torfah},
  title     = {{StreamLAB}: Stream-Based Monitoring of Cyber-Physical Systems},
  booktitle = {Computer Aided Verification (CAV 2019)},
  series    = {LNCS},
  volume    = {11561},
  pages     = {421--431},
  publisher = {Springer},
  year      = {2019}
}

@inproceedings{reese2025timelymon,
  author    = {Lennard Reese and Rafael Castro G. Silva and Dmitriy Traytel},
  title     = {{TimelyMon}: A Streaming Parallel First-Order Monitor},
  booktitle = {Runtime Verification (RV 2024)},
  series    = {LNCS},
  volume    = {15191},
  pages     = {150--160},
  publisher = {Springer},
  year      = {2025}
}

@inproceedings{basin2020scalable,
  author    = {David Basin and Matthieu Gras and Sr{\dj}an Krsti{\'c} and Joshua Schneider},
  title     = {Scalable Online Monitoring of Distributed Systems},
  booktitle = {Runtime Verification (RV 2020)},
  series    = {LNCS},
  volume    = {12399},
  pages     = {197--220},
  publisher = {Springer},
  year      = {2020},
  doi       = {10.1007/978-3-030-60508-7_11}
}

@article{schneider2021scalable,
  author  = {Joshua Schneider and David Basin and Frederik Brix and Sr{\dj}an Krsti{\'c} and Dmitriy Traytel},
  title   = {Scalable Online First-Order Monitoring},
  journal = {International Journal on Software Tools for Technology Transfer},
  volume  = {23},
  number  = {2},
  pages   = {185--208},
  year    = {2021}
}

@inproceedings{donze2010breach,
  author    = {Alexandre Donz{\'e}},
  title     = {Breach, A Toolbox for Verification and Parameter Synthesis of Hybrid Systems},
  booktitle = {Computer Aided Verification (CAV 2010)},
  series    = {LNCS},
  volume    = {6174},
  pages     = {167--170},
  publisher = {Springer},
  year      = {2010}
}

@inproceedings{armbrust2018structured,
  author    = {Michael Armbrust and Tathagata Das and Joseph Torres and Burak Yavuz and Shixiong Zhu and Reynold Xin and Ali Ghodsi and Ion Stoica and Matei Zaharia},
  title     = {Structured Streaming: A Declarative {API} for Real-Time Applications in {Apache Spark}},
  booktitle = {Proceedings of the 2018 International Conference on Management of Data (SIGMOD)},
  pages     = {601--613},
  publisher = {ACM},
  year      = {2018}
}

@inproceedings{maler2007synthesizing,
  author    = {Oded Maler and Dejan Ni{\v{c}}kovi{\'c} and Amir Pnueli},
  title     = {On Synthesizing Controllers from Bounded-Response Properties},
  booktitle = {Computer Aided Verification (CAV 2007)},
  series    = {LNCS},
  volume    = {4590},
  pages     = {95--107},
  publisher = {Springer},
  year      = {2007},
  doi       = {10.1007/978-3-540-73368-3_12}
}

@article{yamaguchi2024rtamt,
  author    = {Tomoya Yamaguchi and Bardh Hoxha and Dejan Ni{\v{c}}kovi{\'c}},
  title     = {{RTAMT} -- Runtime Robustness Monitors with Application to {CPS} and Robotics},
  journal   = {International Journal on Software Tools for Technology Transfer},
  volume    = {26},
  pages     = {79--99},
  year      = {2024},
  doi       = {10.1007/s10009-023-00720-3}
}

@inproceedings{annpureddy2011s,
  author    = {Yashwanth Annpureddy and Che Liu and Georgios Fainekos and Sriram Sankaranarayanan},
  title     = {{S-TaLiRo}: A Tool for Temporal Logic Falsification for Hybrid Systems},
  booktitle = {Tools and Algorithms for the Construction and Analysis of Systems (TACAS 2011)},
  series    = {LNCS},
  volume    = {6605},
  pages     = {254--257},
  publisher = {Springer},
  year      = {2011}
}

@inproceedings{silvetti2025integral,
  author    = {Simone Silvetti and Michele Loreti and Laura Nenzi},
  title     = {Modular and Online Monitoring of Temporal Logic Specification with Integral and Filter},
  booktitle = {Runtime Verification (RV 2025)},
  series    = {LNCS},
  volume    = {16087},
  pages     = {120--139},
  publisher = {Springer},
  year      = {2026},
  doi       = {10.1007/978-3-032-05435-7_8}
}

@article{chen2025ctstl,
  author  = {Hongkai Chen and Zeyu Zhang and Shouvik Roy and Ezio Bartocci and Scott A. Smolka and Scott D. Stoller and Shan Lin},
  title   = {Cumulative-Time Signal Temporal Logic},
  journal = {ACM Transactions on Embedded Computing Systems},
  volume  = {24},
  number  = {5s},
  pages   = {149:1--149:23},
  year    = {2025},
  doi     = {10.1145/3763237}
}

\appendix
\renewcommand{\theHsection}{appendix.\Alph{section}}
\renewcommand{\theHsubsection}{appendix.\Alph{section}.\arabic{subsection}}
\section{Context construction and proof of Theorem 1}
\label{app:context-proof}

\subsection{Construction}
\label{app:context-construction}
Let $B$ be the least positive multiple of $\delta$ with $B\ge\Delta_{\max}$.
For each input $i\in\mathcal I$, a Stateless appends the attribute $\mathsf{src}=i$ to every tuple,\footnote{We assume that the input schema does not contain an attribute named $\mathsf{src}$; otherwise, a fresh name is used.} yielding the uniform schema $T_{\mathrm{ctx}}$.
The tagged streams are physical inputs of the logical input of one Aggregate, whose key function is $f_{\mathrm{key}}$ lifted to $T_{\mathrm{ctx}}$, ignoring $\mathsf{src}$.

The Aggregate uses $W_A=B$ and $W_S=b+3B$.
Write
\begin{equation}
  W_l=[l,l+W_S),\qquad W_S=b+3B,
\end{equation}
where $l\in\{0,B,2B,\ldots\}$.
Window $W_l$ owns the anchors in
\begin{equation*}
  \Omega_l=
  \begin{cases}
    [0,2B), & l=0,\\
    [l+B,l+2B), & l>0;
  \end{cases}
\end{equation*}
these regions partition $\mathbb{R}_{\ge0}$.
The state $\gamma=\langle l,k,D\rangle$ records the window start, key, and a map $D$ from inputs to tagged tuples:
\begin{algorithmic}[1]
    \Function{init}{$l,r,k$}
        \State \Return $\langle l,k,\varnothing\rangle$
    \EndFunction
\end{algorithmic}

\begin{algorithmic}[1]
    \Function{add}{$\gamma,u$}
        \State $\gamma.D[u.\mathsf{src}]\gets \gamma.D[u.\mathsf{src}]\cup\{u\}$
        \State \Return $\gamma$
    \EndFunction
\end{algorithmic}

\begin{algorithmic}[1]
    \Function{get}{$\gamma$}
        \State $O\gets[\,]$
        \For{$\theta\in\operatorname{anchors}(\gamma.D)\cap\Omega_{\gamma.l}$ in increasing order}
            \State $O\gets O\cdot\operatorname{attach}_{\gamma.k}(\ctxfn(\theta,\operatorname{view}(\gamma.D,\theta)))$
        \EndFor
        \State \Return $O$
    \EndFunction
\end{algorithmic}

For a family $D$ of subsets $D_i\subseteq s_i^k$ of the inputs, we write $\operatorname{anchors}(D)$ and $\operatorname{view}(D,\theta)$ for $A_k$ and $C^k(\theta)$ computed with $D_i$ in place of $s_i^k$; $\cdot$ denotes concatenation.
Once $\omega_{\mathrm{in}}\ge l+W_S$ and the results of $W_l$, if any, have been emitted for all keys, the Aggregate advances its output watermark to the right endpoint $l+2B$ of $\Omega_l$, rather than to $l+W_S$.
After $\omega_{\mathrm{in}}=+\infty$ and all windows have been emitted, it advances the output watermark to $+\infty$.

\subsection{Correctness}
This subsection proves the finality claim of \Cref{sec:context} (\Cref{lem:finality}) and \Cref{thm:context-implementation}.
Fix a key $k$ and omit it from the notation.
A $\operatorname{view}(D,\theta)$ is a view built from subsets of the complete inputs.
We say that $D$ \emph{reconstructs} $\theta$ if $\theta\in\operatorname{anchors}(D)$, and that it reconstructs $C^k(\theta)$ if $\operatorname{view}(D,\theta)=C^k(\theta)$.
The anchors \emph{generated} by a tuple $u$ are $\max(0,u.\tau-d)$, $d\in\{0,a,b\}$.

\begin{lemma}[Locality of guarded invocations]
    \label{lem:guard-local}
    Let $\theta\in A_k$.
    \begin{enumerate}
        \item If $\theta$ is nonproductive, a guarded evaluation function returns $[\,]$ on every view built from subsets of the complete inputs.
        \item If $\theta$ is productive, then, for every input $i$, all tuples of $C_i^k(\theta)$ have timestamps in $(\theta-\Delta_{\max},\,\theta+b+\Delta_{\max})$.
    \end{enumerate}
\end{lemma}

\begin{proof}
    If a view built from input subsets passed the guard, then the complete input would contain a tuple at or before $\theta+a$ and one at or after $\theta+b$, for every $i$.
    Thus a nonproductive anchor cannot pass the guard.
    
    Now let $\theta$ be productive and fix $i$.
    If the latest tuple at or before $\theta$ exists and has timestamp below $\theta$, it has a consecutive successor after $\theta$: productivity provides a tuple at or after $\theta+b$, and hence at or after $\theta$.
    By A3, the predecessor is strictly later than $\theta-\Delta_{\max}$.
    A tuple exactly at $\theta$ satisfies the same bound.
    The middle part of the view lies in $(\theta,\theta+b]$.
    Finally, productivity provides a tuple at or before $\theta+a\le\theta+b$.
    If the first tuple at or after $\theta+b$ exists and is after $\theta+b$, it is consecutive to the latest tuple at or before $\theta+b$, which is before $\theta+b$, so A3 places it less than $\Delta_{\max}$ after $\theta+b$.
    These are all components of the view.
\end{proof}

\begin{lemma}[Finality]
    \label{lem:finality}
    At some point while Context runs, let $\omega_{\mathrm{in}}$ be its input watermark and, for every input $i$, let $R_i\subseteq s_i^k$ be the tuples of input $i$ received so far.
    Let $\theta\in A_k$ with $\omega_{\mathrm{in}}\ge\theta+b+\Delta_{\max}$.
    Then $\theta\in\operatorname{anchors}(R)$, every tuple received later generates only anchors greater than $\theta$, and
    \begin{equation*}
        \ctxfn(\theta,\operatorname{view}(R,\theta))=\ctxfn(\theta,C^k(\theta)).
    \end{equation*}
\end{lemma}

\begin{proof}
    By \Cref{def:watermark,def:query}, every tuple received later has timestamp at least $\omega_{\mathrm{in}}$; hence $R_i$ contains every tuple of $s_i^k$ with timestamp below $\omega_{\mathrm{in}}$, in particular below $\theta+b+\Delta_{\max}$.
    A tuple $u$ that generates $\theta$ has $u.\tau\le\theta+b<\omega_{\mathrm{in}}$, since $\theta\ge u.\tau-b$ and $\Delta_{\max}>0$ (A3); so it has been received, and $\theta\in\operatorname{anchors}(R)$.
    A tuple $u$ received later has $u.\tau\ge\omega_{\mathrm{in}}$, so the anchors it generates are at least $u.\tau-b\ge\theta+\Delta_{\max}>\theta$.
    
    If some input $i$ has no tuple at or before $\theta+b$, then neither $\operatorname{view}(R,\theta)_i$ nor $C_i^k(\theta)$ contains a tuple at or before $\theta+a$, and $\ctxfn$ returns $[\,]$ on both, by guardedness.
    Otherwise, fix $i$.
    Since $R_i\subseteq s_i^k$ contains every tuple of $s_i^k$ with timestamp at most $\theta+b$, both sets have the same latest tuple at or before $\theta$ and the same tuples in $(\theta,\theta+b]$.
    If $s_i^k$ has a tuple at or after $\theta+b$, its first such tuple $u^*$ has $u^*.\tau<\theta+b+\Delta_{\max}$: either $u^*.\tau=\theta+b$, or $u^*$ is consecutive to the latest tuple of $s_i^k$ at or before $\theta+b$, which is before $\theta+b$, and A3 applies.
    Hence $u^*\in R_i$, and $u^*$ is also the first tuple of $R_i$ at or after $\theta+b$; otherwise, neither set has a tuple at or after $\theta+b$.
    Thus $\operatorname{view}(R,\theta)=C^k(\theta)$.
\end{proof}

\begin{lemma}[Window reconstruction]
    \label{lem:window-views}
    For every anchor $\theta\in A_k$, let $l$ be the unique window start such that $\theta\in\Omega_l$.
    The tuples stored by $W_l$ reconstruct $\theta$.
    If $\theta$ is productive, they also reconstruct the complete view $C^k(\theta)$.
\end{lemma}

\begin{proof}
    The owned regions partition nonnegative time: $\Omega_0=[0,2B)$, and $\Omega_{jB}=[(j+1)B,(j+2)B)$ for $j\ge1$. Hence $l$ is unique.
    
    The anchor is generated by a tuple $u\in s_i^k$ and a shift $d\in\{0,a,b\}$, with $\theta=\max(0,u.\tau-d)$.
    If $\theta>0$, then $u.\tau=\theta+d\in[\theta,\theta+b]$.
    For $l>0$, $\theta\ge l+B$, while $\theta<l+2B$; consequently
    \begin{equation*}
    l<u.\tau <l+b+2B<l+W_S.
    \end{equation*}
    For $l=0$, the lower bound follows from nonnegative timestamps.
    If $\theta=0$, then $u.\tau\le d\le b<W_S$.
    Thus $u\in W_l$, and the window reconstructs $\theta$.
    
    Suppose now that $\theta$ is productive.
    By \Cref{lem:guard-local}, every tuple in its complete view has timestamp in $(\theta-\Delta_{\max},\theta+b+\Delta_{\max})$.
    If $l>0$, then $\theta-\Delta_{\max}\ge\theta-B\ge l$; for $l=0$, timestamps are nonnegative.
    Moreover,
    \begin{equation*}
        \theta+b+\Delta_{\max}\le\theta+b+B<l+b+3B=l+W_S.
    \end{equation*}
    Hence every tuple of $C^k(\theta)$ belongs to $W_l$.
    Since the window contains subsets of the complete inputs, its latest tuple at or before $\theta$, all tuples in $(\theta,\theta+b]$, and its first tuple at or after $\theta+b$ are exactly those of the complete view.
\end{proof}

\begin{lemma}[Window readiness]
    \label{lem:readiness}
    When $\omega_{\mathrm{in}}\ge l+W_S$, the state of $W_l$ contains every input tuple belonging to that window and can no longer change.
    Consequently, $\mathrm{get}$ invokes $\ctxfn$ on every anchor owned by $\Omega_l$ that the window reconstructs.
    When $\omega_{\mathrm{in}}=+\infty$, every anchor has been processed by its owner.
\end{lemma}

\begin{proof}
    Each Stateless tagger emits exactly one tuple per input tuple, preserving its timestamp, value, identifying attributes, and watermarks, and adding only its input label.
    The lifted key function sends equally keyed tuples from all inputs to the same Aggregate state, while $\mathsf{src}$ preserves their input partition.
    Once the input watermark reaches $l+W_S$, every tuple with timestamp below this half-open boundary has been received, and no later tuple can belong to $W_l$. Thus
    \begin{equation*}
        \gamma.D[i] = \{u\in s_i^k\mid l\le u.\tau<l+W_S\}
    \end{equation*}
    when $\mathrm{get}$ runs.
    
    The loop in $\mathrm{get}$ processes all anchors reconstructed from these sets and owned by $\Omega_l$.
    By \Cref{lem:window-views}, every global anchor is reconstructed by its unique owner.
    Because the inputs are finite, $\mathsf{wm}(+\infty)$ completes every window containing an input tuple, and each owner contains a tuple generating its anchor.
\end{proof}

\begin{lemma}[Output watermark]
    \label{lem:ctx-watermark}
    After the construction emits all results of $W_l$ for every key, forwarding the watermark at the right endpoint of $\Omega_l$ is valid, and it follows every output with a smaller timestamp (\Cref{def:aggregate}).
    Once all windows have completed, forwarding $+\infty$ is valid.
\end{lemma}

\begin{proof}
    Let $e_l$ be the right endpoint of $\Omega_l$: $e_0=2B$, and $e_l=l+2B$ for $l>0$.
    Windows are emitted in increasing start-time order.
    Every later window owns only anchors at or after $e_l$, and every nonempty result has the timestamp of its anchor.
    Hence no tuple emitted after $W_l$ has timestamp below $e_l$.
    Conversely, an output with timestamp below $e_l$ belongs to a window starting at or before $l$, which is emitted before $e_l$; and $e_l$ increases with $l$, so the watermarks are monotone.
    After all windows have completed, no result remains, so $+\infty$ is valid.
\end{proof}

\begin{proof}[of \Cref{thm:context-implementation}]
    Fix an anchor $\theta\in A_k$, and let $W_l$ be its unique owner.
    \Cref{lem:window-views} shows that $W_l$ reconstructs $\theta$.
    If $\theta$ is productive, it also reconstructs exactly $C^k(\theta)$, so $\mathrm{get}$ returns exactly
    \begin{equation*}
      \operatorname{attach}_k \bigl(\ctxfn(\theta,C^k(\theta))\bigr) =O_\theta.
    \end{equation*}
    If $\theta$ is nonproductive, both the Context invocation and every window-local invocation return $[\,]$ by guardedness and \Cref{lem:guard-local}.
    Conversely, every anchor reconstructed by a window is generated by a complete-input tuple and therefore belongs to $A_k$.
    Thus the construction emits only tuples of $o^k$, and emits all of them.
    
    Unique ownership invokes $\ctxfn$ at each anchor at most once.
    Within a window, $\mathrm{get}$ visits anchors in increasing order; windows and their disjoint owned regions are also emitted in increasing order.
    Since a nonempty result at $\theta$ has timestamp $\theta$, the resulting tuples are emitted in increasing timestamp order.
    The operation $\operatorname{attach}_k$ only reinserts the identifying attributes and does not change timestamps, values, or order.
    Moreover, $\theta\in\Omega_l\subseteq W_l$, so every tuple returned by $\mathrm{get}$ satisfies the Aggregate output-window requirement.
    
    By \Cref{lem:readiness}, $O_\theta$ is emitted once $\omega_{\mathrm{in}}\ge l+W_S$.
    If its tuple has timestamp $\tau=\theta$, then $l\le\tau$, and therefore
    \begin{equation*}
        l+W_S=l+b+3B\le\tau+b+3B.
    \end{equation*}
    This proves the stated latency.
    \Cref{lem:ctx-watermark} proves the validity of the output watermarks, and \Cref{lem:readiness} shows that $\mathsf{wm}(+\infty)$ causes every remaining output to be emitted before the construction forwards $\mathsf{wm}(+\infty)$.
    Hence the construction implements \Cref{def:context}.
\end{proof}

\section{Proof of Correctness}
\label{sec:correctness}
This appendix proves \Cref{thm:correctness}.
Appendix~\ref{app:stl-boolean} gives the Boolean semantics in full; Appendix~\ref{app:signal-semantics} details the semantics of each operator as a signal transformer; Appendix~\ref{app:stateless} shows that the semantics is local and that the Stateless mappings are correct; Appendix~\ref{app:context-mappings} shows that each Context-based mapping computes exactly the semantics of its operator; Appendix~\ref{app:main-proof} proves the theorem by induction on the formula.
As in \Cref{sec:stl_ops}, we fix a key and omit it, and we give statements and proofs for $\rho$; those for $\chi$ follow by replacing $\rho$ with $\chi$ and $V_\rho$ with $V_\chi$.

\subsection{Boolean semantics of \acrshort{stl}}
\label{app:stl-boolean}
We give in full the Boolean semantics summarized after \Cref{def:stl-semantics}.

\begin{definition}[Boolean semantics of \acrshort{stl}]\label{def:stl-boolean}
    Let $w$ be a trace and $t\in\Dom_\varphi(w)$.
    The \emph{Boolean semantics} $\chi(\varphi,w,t)\in\{\top,\bot\}$ is defined inductively by
    \begin{align*}
        \chi(\top,w,t) &= \top\\
        \chi(x_i\bowtie c,w,t) &= \top\ \text{ if } x_i(t)\bowtie c,\quad \bot\ \text{ otherwise}\\
        \chi(\neg\varphi,w,t) &= \neg\,\chi(\varphi,w,t)\\
        \chi(\varphi\wedge\psi,w,t) &= \chi(\varphi,w,t)\wedge\chi(\psi,w,t)\\
        \chi(\varphi\,U_{[a,b]}\,\psi,w,t) &= \bigvee_{t'\in[t+a,t+b]}\Bigl(\chi(\psi,w,t')\wedge\bigwedge_{t''\in[t,t']}\chi(\varphi,w,t'')\Bigr)
    \end{align*}
    where, on the right-hand sides, $\neg$ and $\wedge$ are Negation and conjunction of truth values, and $\bigvee$ and $\bigwedge$ are disjunction and conjunction over a set of truth values.
    We write $\chi(\varphi,w)$ for the signal $t\mapsto\chi(\varphi,w,t)$; from \Cref{sec:stl_ops} on, $\top$ and $\bot$ are encoded as $+\infty$ and $-\infty$.
\end{definition}

Thus $\chi(\varphi\,U_{[a,b]}\,\psi,w,t)=\top$ iff there is $t'\in[t+a,t+b]$ such that $\chi(\psi,w,t')=\top$ and $\chi(\varphi,w,t'')=\top$ for all $t''\in[t,t']$.
This Until is \emph{non-strict}: $\varphi$ is required on the closed interval $[t,t']$, including $t$ and the witness $t'$; this is one of several variants in the literature.
For the derived operators $\Diamond_{[a,b]}\varphi\equiv\top\,U_{[a,b]}\,\varphi$ and $\Box_{[a,b]}\varphi\equiv\neg\Diamond_{[a,b]}\neg\varphi$, this gives
\begin{align*}
  \chi(\Diamond_{[a,b]}\varphi,w,t)&=\bigvee_{t'\in[t+a,t+b]}\chi(\varphi,w,t'),\\
  \chi(\Box_{[a,b]}\varphi,w,t)&=\bigwedge_{t'\in[t+a,t+b]}\chi(\varphi,w,t').
\end{align*}

\subsection{Operators as signal transformers}
\label{app:signal-semantics}
We make \Cref{def:signal-semantics} explicit, operator by operator.
The \emph{bounds} of an operator $op$ are $a_{op}=a$ and $b_{op}=b$ for $U_{[a,b]}$, $\Diamond_{[a,b]}$, and $\Box_{[a,b]}$, and $a_{op}=b_{op}=0$ otherwise.

\begin{definition}[Operator semantics]
    \label{def:semantics}
    For signals $x,y$ and a binary operator $op$, the signal $\mathsf{Sem}_{op}(x,y)$ has time domain
    \begin{equation*}
        \Dom_{op}(x,y)=\{t\in\mathbb{R}_{\ge0}\mid[t,t+b_{op}]\subseteq\dom x,\ [t+a_{op},t+b_{op}]\subseteq\dom y\},
    \end{equation*}
    and, for a unary operator $op$, $\mathsf{Sem}_{op}(x)$ has time domain $\Dom_{op}(x)=\{t\in\mathbb{R}_{\ge0}\mid[t+a_{op},t+b_{op}]\subseteq\dom x\}$; its value at $t$ is given by the rule for $op$ in \Cref{def:stl-semantics}, with $x$ and $y$ in place of the semantics of the left and right operands, and for Eventually and Globally by the rules of their abbreviations $\top\,U_{[a,b]}\,\varphi$ and $\neg\Diamond_{[a,b]}\neg\varphi$.
\end{definition}

\Cref{def:signal-semantics} thus reads: $\rho(\top,w)$ is $+\infty$ on $\mathbb{R}_{\ge0}$, $\rho(x_i\bowtie c,w)=\mathsf{Sem}_{{\bowtie}c}(x_i)$, $\rho(op\,\varphi,w)=\mathsf{Sem}_{op}(\rho(\varphi,w))$, and $\rho(\varphi\mathbin{op}\psi,w)=\mathsf{Sem}_{op}(\rho(\varphi,w),\rho(\psi,w))$; and likewise for $\chi$.
Where it is defined, $\rho(\varphi,w,t)$ coincides with the value of \Cref{def:stl-semantics} for every extension of $w$ to $\mathbb{R}_{\ge0}$.

\paragraph{Eventually and Globally.}
Since $\rho(\top,w)$ is $+\infty$ on $\mathbb{R}_{\ge0}$, the inner infimum in the rule of Until disappears, so
\begin{equation*}
    \mathsf{Sem}_{\Diamond_{[a,b]}}(x)(t)=\sup_{t'\in[t+a,t+b]}x(t'),
\end{equation*}
and $\Dom_{\Diamond}(x)=\Dom_U(\rho(\top,w),x)$: Eventually has the same semantics as an abbreviation and as an operator.
Likewise, Globally, with the rule of its abbreviation $\neg\Diamond_{[a,b]}\neg\varphi$, gives $\mathsf{Sem}_{\Box_{[a,b]}}(x)(t)=\inf_{t'\in[t+a,t+b]}x(t')$ on $\Dom_\Box(x)=\Dom_\Diamond(x)$.
In particular,
\begin{align*}
    \rho(\Diamond_{[a,b]}\varphi,w,t)&=\sup_{t'\in[t+a,t+b]}\rho(\varphi,w,t'),\\
    \rho(\Box_{[a,b]}\varphi,w,t)&=\inf_{t'\in[t+a,t+b]}\rho(\varphi,w,t').
\end{align*}

\paragraph{Domains.}
If $\dom x=[\lo_x,\hi_x]$ and $\dom y=[\lo_y,\hi_y]$, as for the signals denoted by nonempty streams, let $\lo=\max(\lo_x,\lo_y)$ and $\hi=\min(\hi_x,\hi_y)$.
When nonempty,
\begin{align*}
    \Dom_{op}(x,y)&=[\max(0,\lo_x,\lo_y-a_{op}),\,\hi-b_{op}],\\
    \Dom_\Diamond(x)&=[\max(0,\lo_x-a),\,\hi_x-b].
\end{align*}
The first interval starts no later than $\lo$, and $\lo\in\Dom_{op}(x,y)$ whenever $\lo\le\hi-b_{op}$.

\subsection{Locality and Stateless mappings}
\label{app:stateless}
The value of an operator at $t$ depends only on its operands on $[t,t+b_{op}]$; hence restricting the operands can only restrict the result.

\begin{lemma}[Locality]
    \label{lem:locality}
    For every binary operator $op$, if $x\restr x'$ and $y\restr y'$, then $\mathsf{Sem}_{op}(x,y)\restr\mathsf{Sem}_{op}(x',y')$; for every unary operator $op$, if $x\restr x'$, then $\mathsf{Sem}_{op}(x)\restr\mathsf{Sem}_{op}(x')$.
\end{lemma}

\begin{proof}
    Since $\dom x\subseteq\dom x'$ and $\dom y\subseteq\dom y'$, $\Dom_{op}(x,y)\subseteq\Dom_{op}(x',y')$.
    For $t\in\Dom_{op}(x,y)$, the value $\mathsf{Sem}_{op}(x,y)(t)$ in \Cref{def:semantics} depends only on the values of $x$ on $[t,t+b_{op}]$ and of $y$ on $[t+a_{op},t+b_{op}]$, which lie in $\dom x$ and $\dom y$, where $x=x'$ and $y=y'$.
    The unary case is the same, without $y$.
\end{proof}

\begin{lemma}[Stateless mappings]
    \label{lem:pointwise}
    Let a Stateless operator use $\mathrm{process}(u)=[\langle u.\tau,h(u.v)\rangle]$ with $h:V\to V'$.
    If its input $s$ satisfies A1--A3 with values in $V$, then its output $o$ satisfies A1--A3 with values in $V'$, $\dom\den{o}=\dom\den{s}$, and $\den{o}(t)=h(\den{s}(t))$ for every $t\in\dom\den{s}$.
\end{lemma}

\begin{proof}
    The output has one tuple per input tuple, with the same timestamp, so $o$ and $s$ have the same timestamps; this gives A1--A3 and $\dom\den{o}=\dom\den{s}$.
    Values lie in $V'$ by the type of $h$.
    For every $t\in\dom\den{s}$, the tuples selected by $\val(o,t)$ and $\val(s,t)$ have the same timestamp, so $\den{o}(t)=h(\den{s}(t))$.
\end{proof}

\subsection{Context-based mappings}
\label{app:context-mappings}

\begin{proposition}[Context-based mappings]
    \label{prop:mappings}
    Let $op$ be $\wedge$, $U_{[a,b]}$, $\Diamond_{[a,b]}$, or $\Box_{[a,b]}$, let the inputs $s_\varphi$ (and $s_\psi$) of its mapping satisfy A1--A3 with values in $V_\rho$ and denote $x$ (and $y$), and let $o$ be its output~\eqref{eq:context-output}. Then:
    \begin{description}
        \item[Exactness] $\den{o}=\mathsf{Sem}_{op}(x,y)$ (for Eventually and Globally, $\mathsf{Sem}_{op}(x)$); in particular, $\dom\den{o}=\Dom_{op}(x,y)$, which, when nonempty, starts and ends at anchors;
        \item[Composability] $o$ satisfies A1--A3 with values in $V_\rho$.
    \end{description}
\end{proposition}

Throughout, we fix such a mapping, with bounds $a\le b$ ($a=b=0$ for Conjunction), anchors $A$, views $C_i$ (for $C_i(\theta)$), $s_{\mathcal I}=\bigcup_{i\in\mathcal I}s_i$, and $z=\mathsf{Sem}_{op}(x,y)$; for Eventually and Globally, $s_\psi$ and $y$ are omitted, and $z=\mathsf{Sem}_{op}(x)$.
Anchors and views are those of the complete inputs (\Cref{def:context}).

\begin{lemma}[Views]
    \label{lem:views}
    Let $\theta\in A$, $i\in\mathcal I$, and $\theta\le\eta_1\le\eta_2\le\theta+b$. Then:
    \begin{enumerate}
        \item $\val(i,\eta_1)=\val(s_i,\eta_1)$, and one is defined iff the other is;
        \item $\covers_i(\eta_1,\eta_2)$ holds, \ie, $C_i$ has a tuple at or before $\eta_1$ and one at or after $\eta_2$, iff $[\eta_1,\eta_2]\subseteq\dom\den{s_i}$;
        \item $\tsf(\eta_1,\eta_2)=\{u.\tau\mid u\in s_{\mathcal I},\ \eta_1<u.\tau\le\eta_2\}$.
    \end{enumerate}
\end{lemma}

\begin{proof}
    By \Cref{sec:context}, $C_i\subseteq s_i$ consists of the latest tuple of $s_i$ at or before $\theta$, every tuple of $s_i$ with timestamp in $(\theta,\theta+b]$, and the first tuple of $s_i$ at or after $\theta+b$, whenever they exist.
    \begin{enumerate}[(1)]
    \item\label{item:app-proof-tuples}
    The tuples of $s_i$ at or before $\eta_1$ are those at or before $\theta$, whose latest one is in $C_i$, and those in $(\theta,\eta_1]\subseteq(\theta,\theta+b]$, which are all in $C_i$.
    Hence, as $C_i\subseteq s_i$, the latest tuple at or before $\eta_1$ is the same in $C_i$ and in $s_i$, and exists in one iff it exists in the other.

    \item If $s_i$ is empty, so is $C_i$, and both sides are false.
    Otherwise $\dom\den{s_i}=[\tau_{\min}(s_i),\tau_{\max}(s_i)]$, and the inclusion holds iff $s_i$ has a tuple at or before $\eta_1$ and one at or after $\eta_2$.
    The first condition holds in $s_i$ iff it holds in $C_i$, by \ref{item:app-proof-tuples}.
    For the second, $C_i\subseteq s_i$ gives one direction.
    Conversely, let $u\in s_i$ with $u.\tau\ge\eta_2$.
    If $u.\tau\ge\theta+b$, the first tuple of $s_i$ at or after $\theta+b$ is in $C_i$, and its timestamp is at least $\theta+b\ge\eta_2$.
    If $\theta<u.\tau<\theta+b$, then $u\in C_i$.
    Otherwise $u.\tau\le\theta\le\eta_1\le\eta_2\le u.\tau$, so $u.\tau=\theta$ and $u$ is the latest tuple at or before $\theta$, which is in $C_i$.

    \item Since $(\eta_1,\eta_2]\subseteq(\theta,\theta+b]$, every tuple of $s_{\mathcal I}$ with timestamp in $(\eta_1,\eta_2]$ is in the view of its input, and every view is a subset of its input.
\end{enumerate}
\end{proof}

The supremum in the semantics of Until ranges over a dense interval; the next lemma reduces it to finitely many witnesses.

\begin{lemma}[Witnesses]
    \label{lem:witnesses}
    Let $op=U_{[a,b]}$, $t\in\Dom_{op}(x,y)$, and $Z_t=\{t+a\}\cup\{u.\tau\mid u\in s_{\mathcal I},\ t+a<u.\tau\le t+b\}$. Then
    \begin{equation*}
        z(t)=\max_{\zeta\in Z_t}\min\bigl(y(\zeta),\min x([t,\zeta])\bigr).
    \end{equation*}
\end{lemma}

\begin{proof}
    Since $[t,t+b]\subseteq\dom x$ and $[t+a,t+b]\subseteq\dom y$, the right-hand side is defined, and $x([t,\zeta])$ is finite by \Cref{eq:values}.
    For $t'\in[t+a,t+b]$, let $r(t')=\min\bigl(y(t'),\inf x([t,t'])\bigr)$ and $\bar\zeta=\max\{\zeta\in Z_t\mid\zeta\le t'\}$, which exists since $t+a\in Z_t$.
    No tuple of $s_{\mathcal I}$ has timestamp in $(\bar\zeta,t']$, since it would belong to $Z_t$.
    Hence $y(t')=y(\bar\zeta)$ and, by \Cref{eq:values}, $x([t,t'])=x([t,\bar\zeta])$, so that $r(t')=r(\bar\zeta)$.
    Since $Z_t\subseteq[t+a,t+b]$, the supremum of $r$ over $[t+a,t+b]$ is its maximum over the finite set $Z_t$.
\end{proof}

\begin{lemma}[Constancy]
    \label{lem:constancy}
    Let $\theta\in A$ and $t\ge\theta$ be such that no anchor lies in $(\theta,t]$.
    Then:
    \begin{enumerate}
        \item For $d\in\{0,a,b\}$, no tuple of $s_{\mathcal I}$ has timestamp in $(\theta+d,\,t+d]$.
        Hence, for every $i\in\mathcal I$, $\val(s_i,t+d)=\val(s_i,\theta+d)$, one being defined iff the other is; and, for $d_1<d_2$ in $\{0,a,b\}$, $s_{\mathcal I}$ has the same timestamps in $(t+d_1,t+d_2]$ as in $(\theta+d_1,\theta+d_2]$.
        \item If $\theta,t\in\Dom_{op}(x,y)$, then $z(t)=z(\theta)$.
    \end{enumerate}
\end{lemma}

\begin{proof}
    \begin{enumerate}[(1)]
        \item\label{item:app-constancy-proof-1} A tuple $u$ with $\theta+d<u.\tau\le t+d$ would generate the anchor $\max(0,u.\tau-d)=u.\tau-d\in(\theta,t]$, as $u.\tau-d>\theta\ge0$, contrary to the assumption.
        Hence $s_i$ has the same tuples at or before $t+d$ as at or before $\theta+d$; and the timestamps in $(t+d_1,t+d_2]$ and in $(\theta+d_1,\theta+d_2]$ differ only by timestamps in $(\theta+d_1,t+d_1]$ or $(\theta+d_2,t+d_2]$, and there are none.
        \item We use \ref{item:app-constancy-proof-1} and \Cref{eq:values} throughout.
        \emph{Conjunction:} $x(t)=\val(s_\varphi,t)=\val(s_\varphi,\theta)=x(\theta)$, with $d=0$, and similarly for $y$.
        \emph{Eventually and Globally:} $x([t+a,t+b])=x([\theta+a,\theta+b])$, by~(1) with $d=a$ and with $(d_1,d_2)=(a,b)$, and $z$ is the maximum (for Globally, the minimum) of this set.
        \emph{Until:} we compare the formulae of \Cref{lem:witnesses} at $t$ and at $\theta$.
        By \ref{item:app-constancy-proof-1} with $(d_1,d_2)=(a,b)$, $Z_t\setminus\{t+a\}=Z_\theta\setminus\{\theta+a\}$.
        For $\zeta$ in this common set, $x([t,\zeta])=x([\theta,\zeta])$, since $x$ is constant on $[\theta,t]$ ($d=0$).
        For the remaining points, $y(t+a)=y(\theta+a)$ ($d=a$), and $x([t,t+a])=x([\theta,\theta+a])$ ($d=0$ and $(d_1,d_2)=(0,a)$; if $a=0$, both sets are $\{x(\theta)\}$).
        Hence the two maxima coincide.
    \end{enumerate}
\end{proof}

\begin{lemma}[Evaluation function]
    \label{lem:process}
    For every anchor $\theta\in A$, $\ctxfn$ returns $[\langle\theta,z(\theta)\rangle]$ if $\theta\in\Dom_{op}(x,y)$, and $[\,]$ otherwise.
\end{lemma}

\begin{proof}
    By \Cref{lem:views}(2), the guard holds iff each input is defined where the operator reads it at $\theta$, \ie, iff $\theta\in\Dom_{op}(x,y)$.
    Assume it does.
    The function $\ctxfn$ evaluates each input only where the operator reads it, so, by \Cref{lem:views}(1), $\val(\varphi,\eta)=x(\eta)$ and $\val(\psi,\eta)=y(\eta)$ at every point $\eta$ it evaluates.
    \emph{Conjunction:} $\ctxfn$ returns $\min(x(\theta),y(\theta))=z(\theta)$.
    \emph{Eventually and Globally:} by \Cref{lem:views}(3), $E=\{\theta+a\}\cup\{u.\tau\mid u\in s_\varphi,\ \theta+a<u.\tau\le\theta+b\}$, so $x(E)=x([\theta+a,\theta+b])$ by \Cref{eq:values}, and $\ctxfn$ returns its maximum (for Globally, its minimum), $z(\theta)$.
    \emph{Until:} by \Cref{lem:views}(3), $E=\{\theta,\theta+a\}\cup\{u.\tau\mid u\in s_{\mathcal I},\ \theta<u.\tau\le\theta+b\}$; in particular, $E\cap[\theta+a,\theta+b]=Z_\theta$.
    After the loop,
    \begin{equation*}
        m=\max_{\zeta\in Z_\theta}\min\bigl(y(\zeta),\min x(E\cap[\theta,\zeta])\bigr).
    \end{equation*}
    For $\zeta\in Z_\theta$, the set $E\cap[\theta,\zeta]$ contains $\theta$ and every timestamp of $s_\varphi$ in $(\theta,\zeta]$, so $x(E\cap[\theta,\zeta])=x([\theta,\zeta])$ by \Cref{eq:values}.
    Hence $m=z(\theta)$ by \Cref{lem:witnesses}.
\end{proof}

\begin{proof}[of \Cref{prop:mappings}]
    By \Cref{eq:context-output} and \Cref{lem:process}, $o$ consists of the tuples $\langle\theta,z(\theta)\rangle$ for $\theta\in P=A\cap\Dom_{op}(x,y)$, in increasing order of $\theta$.
    If $\Dom_{op}(x,y)$ is empty, $o$ is empty, and $\den{o}$ and $z$ both have empty domain.
    Otherwise every input is nonempty and, by Appendix~\ref{app:signal-semantics}, $\Dom_{op}(x,y)=[L,R]$ with $R=\hi-b$, where $\hi$ is the smallest last timestamp of the inputs, and $L=\max(\lo_x,\lo_y)$ for Conjunction, $L=\max(\lo_x,\lo_y-a)$ for Until (as $\lo_x\ge0$), and $L=\max(0,\lo_x-a)$ for Eventually and Globally.
    We use two facts.
    
    \emph{Fact 1: $L$ and $R$ are anchors.}
    $\hi$ is the last timestamp of some input and $\hi-b=R\ge L\ge0$, so $R$ is an anchor ($d=b$).
    $\lo_x$ and $\lo_y$ are first timestamps of inputs, so $\lo_x$, $\lo_y$ ($d=0$), $\lo_y-a$ when it is at least $\lo_x\ge0$ ($d=a$), and $\max(0,\lo_x-a)$ ($d=a$) are anchors; hence so is $L$.
    
    \emph{Fact 2: every anchor $\theta\in[L,R)$ has an anchor in $(\theta,\theta+\Delta_{\max}]$.}
    Let $i$ be the input that the operator reads on $[\theta+a,\theta+b]$: $\psi$ for Until, $\varphi$ for Eventually and Globally, and either for Conjunction.
    Since $[\theta+a,\theta+b]\subseteq\dom\den{s_i}$, $s_i$ has a latest tuple $u$ at or before $\theta+a$.
    Since $\theta<R$ and $a\le b$, $\theta+a<\hi\le\tau_{\max}(s_i)$, so $u$ has a consecutive tuple $u'$, with $\theta+a<u'.\tau\le u.\tau+\Delta_{\max}\le\theta+a+\Delta_{\max}$ by A3; and $u'.\tau-a\in(\theta,\theta+\Delta_{\max}]$ is an anchor ($d=a$).
    
    \emph{Exactness.}
    By Fact~1, $L,R\in P$, so the first and last timestamps of $o$ are $L$ and $R$, and $\dom\den{o}=[L,R]=\Dom_{op}(x,y)$, which starts and ends at anchors.
    Let $t\in[L,R]$, and let $\theta$ be the largest anchor at or before $t$; then $\theta\ge L$, so $\theta\in P$, and $\langle\theta,z(\theta)\rangle$ is the latest tuple of $o$ at or before $t$.
    No anchor lies in $(\theta,t]$, so $\den{o}(t)=z(\theta)=z(t)$ by \Cref{lem:constancy}(2).
    
    \emph{Composability.}
    The timestamps of $o$ are distinct anchors, hence grid points (A1, A2).
    Consecutive ones are consecutive anchors $\theta<\theta'$ in $[L,R]$, with $\theta<R$, hence at most $\Delta_{\max}$ apart by Fact~2 (A3).
    The values of $o$ are minima and maxima of values of the inputs (\Cref{lem:process}), so they lie in $V_\rho$, and in $V_\chi$ if the inputs do.
\end{proof}

\subsection{Main theorem}
    \label{app:main-proof}
    \begin{proof}[of \Cref{thm:correctness}]
    For a node $\xi$ of the syntax tree, let $o_\xi$ be the output of its operator on its complete inputs (Definitions~\ref{def:query}, \ref{def:stateless}, and~\ref{def:context}); claims (a)--(c) below concern these outputs and do not depend on how the query is executed, which we discuss at the end.
    
    \emph{Induction.}
    We show by induction on the syntax tree, possibly with Eventually and Globally nodes compiled to their dedicated mappings, that every node $\xi$ satisfies:
    \begin{enumerate*}[(a)]
        \item\label{item:mainproof-ind-1} $\den{o_\xi}\restr\rho(\xi,w)$;
        \item\label{item:mainproof-ind-2} if $\dom w=[T_0,T_1]$ is nonempty, then $[T_0,T_1-\horizon{\xi}]\subseteq\dom\den{o_\xi}$; and
        \item\label{item:mainproof-ind-3} $o_\xi$ satisfies A1--A3 with values in $V_\rho$.
    \end{enumerate*}
    For $\xi=\varphi$, these are the three claims.
    Abbreviations compiled through their definitions are covered by the cases of True, Negation, and Until, and have the same horizon.
    
    \emph{$\xi=x_i\bowtie c$.}
    \Cref{lem:pointwise}, with $g_{\bowtie c}$ from $\mathbb{R}$ to $V_\rho$, gives \ref{item:mainproof-ind-3} and $\den{o_\xi}=\mathsf{Sem}_{{\bowtie}c}(\den{s_i})=\rho(\xi,w)$, with domain $\dom\den{s_i}\supseteq\dom w$; hence \ref{item:mainproof-ind-1} and \ref{item:mainproof-ind-2}.
    
    \emph{$\xi=\top$.}
    True has input $s_1$ (\Cref{sec:compilation-correctness}).
    \Cref{lem:pointwise}, with the constant $h=+\infty$, gives \ref{item:mainproof-ind-3} and that $\den{o_\xi}$ is $+\infty$ on $\dom\den{s_1}\supseteq\dom w$; since $\rho(\top,w)$ is $+\infty$ on $\mathbb{R}_{\ge0}$ and $\horizon{\top}=0$, \ref{item:mainproof-ind-1} and \ref{item:mainproof-ind-2} hold.
    
    \emph{$\xi=\neg\xi_1$.}
    By \ref{item:mainproof-ind-3} for $\xi_1$, \Cref{lem:pointwise} applies, with $h(v)=-v$ from $V_\rho$ to $V_\rho$, and gives \ref{item:mainproof-ind-3} and $\den{o_\xi}=\mathsf{Sem}_{\neg}(\den{o_{\xi_1}})$, with domain $\dom\den{o_{\xi_1}}$; hence \ref{item:mainproof-ind-2} by \ref{item:mainproof-ind-2} for $\xi_1$, since $\horizon{\xi}=\horizon{\xi_1}$.
    By \ref{item:mainproof-ind-1} for $\xi_1$ and \Cref{lem:locality}, $\den{o_\xi}\restr\mathsf{Sem}_{\neg}(\rho(\xi_1,w))=\rho(\xi,w)$.
    
    \emph{$\xi=\xi_1\mathbin{op}\xi_2$ with $op\in\{\wedge,U_{[a,b]}\}$, or $\xi=op\,\xi_1$ with $op\in\{\Diamond_{[a,b]},\Box_{[a,b]}\}$ compiled to its dedicated mapping.}
    Let $y_j=\den{o_{\xi_j}}$; for Eventually and Globally, $y_2$ and $\xi_2$ are omitted below.
    By \ref{item:mainproof-ind-3} for the children, \Cref{prop:mappings} applies: it gives \ref{item:mainproof-ind-3} and $\den{o_\xi}=\mathsf{Sem}_{op}(y_1,y_2)$.
    \begin{enumerate*}[(a)]
        \item By \ref{item:mainproof-ind-1} for the children and \Cref{lem:locality},
    $\den{o_\xi}=\mathsf{Sem}_{op}(y_1,y_2)\restr\mathsf{Sem}_{op}(\rho(\xi_1,w),\rho(\xi_2,w))=\rho(\xi,w)$, by \Cref{def:semantics}.
        \item Assume that $\dom w=[T_0,T_1]$ is nonempty, let $t\in[T_0,T_1-\horizon{\xi}]$, and let $m$ be the largest horizon of the children, so that $\horizon{\xi}=b_{op}+m$.
    \end{enumerate*}
    By \ref{item:mainproof-ind-2} for the children, $[T_0,T_1-m]\subseteq\dom y_j$ for every $j$, and $[t,t+b_{op}]\subseteq[T_0,T_1-m]$.
    Since the operator reads its operands at $t$ only within $[t,t+b_{op}]$, $t\in\Dom_{op}(y_1,y_2)=\dom\den{o_\xi}$.
    
    \emph{Exactness.}
    If $\varphi$ does not contain $\top$ (with Eventually and Globally compiled to their dedicated mappings), then \ref{item:mainproof-ind-1} holds with equality: the cases above give $\den{o_\xi}=\rho(\xi,w)$ for predicates, and $\den{o_\xi}=\mathsf{Sem}_{op}(\rho(\xi_1,w),\rho(\xi_2,w))=\rho(\xi,w)$ for the other operators, by induction.
    
    \emph{Execution.}
    By induction along $Q_\varphi$, from the sources, every node, when executed, emits exactly the tuples of its output, with valid watermarks that become $+\infty$.
    A source does, since its stream is finite (\Cref{def:watermark}).
    A Stateless node emits, for every input tuple, the tuples returned by $\mathrm{process}$, with the same timestamp, and forwards its input watermark $\omega_{\mathrm{in}}$ (\Cref{def:query,def:stateless}), so its output watermarks are valid and become $+\infty$ with $\omega_{\mathrm{in}}$.
    A Context node, whose inputs carry valid watermarks that become $+\infty$ by the induction hypothesis, does by \Cref{def:context}, and so does its implementation with Stateless and Aggregate (\Cref{thm:context-implementation}), since its inputs, the outputs of its children, satisfy A1--A3 by \ref{item:mainproof-ind-3}.
    Since no node emits a tuple outside its output, every tuple emitted while the inputs are still arriving is a tuple of the final output.
\end{proof}

\end{document}